\documentclass[reqno]{amsart}
\usepackage[foot]{amsaddr}
\usepackage{graphicx}
\graphicspath{ {./figures/} }
\usepackage[margin=3cm]{geometry}
\usepackage{amsmath, amssymb,amsthm}
\usepackage[scr=rsfs]{mathalpha}
\usepackage[shortlabels]{enumitem}
\usepackage{mlmodern}
\DeclareSymbolFont{largesymbols}{OMX}{cmex}{m}{n} 
\usepackage{mathtools} 
\usepackage{stmaryrd} 
\usepackage{tikz}
\usetikzlibrary{decorations.pathreplacing,patterns,math,external,decorations.pathmorphing,arrows.meta}
\usepackage{upref} 
\usepackage[colorlinks]{hyperref}
\hypersetup{citecolor=blue,filecolor=blue,linkcolor=blue,urlcolor=navyblue}
\definecolor{navyblue}{rgb}{0.0, 0.0, 0.5}

\newtheorem{thm}{Theorem}[section]

\newtheorem{lem}[thm]{Lemma}
\newtheorem{cor}[thm]{Corollary}
\theoremstyle{definition}

\newtheorem{rmk}{Remark}[section]

\newtheorem*{claim*}{Claim}

\newcommand{\C}{\mathbb{C}}

\renewcommand{\Re}{\operatorname{\mathrm{Re}}}

\newcommand{\E}{\mathbf{E}}
\newcommand{\oneb}{\mathbf{1}}
\renewcommand{\P}{\mathbf{P}}

\newcommand{\dsim}{\sim}

\newcommand{\Tr}{\operatorname{Tr}}

\newcommand{\U}{\mathrm{U}}

\newcommand{\op}[1]{\operatorname{#1}}

\newcommand{\rank}{\op{rank}}

\newcommand{\subs}{A}
\newcommand{\twirl}{\mathcal T}
\newcommand{\proj}{\Pi}

\newcommand{\eqm}{\mathrm{eq}}
\newcommand{\neqm}{\mathrm{neq}}
\newcommand{\scrtime}{\mathrm{scr}}

\DeclareMathOperator{\poly}{poly}

\newcommand\numberthis{\stepcounter{equation}\tag{\theequation}}
\numberwithin{equation}{section}

\makeatletter 
\def\l@subsection{\@tocline{2}{0pt}{2.5pc}{5pc}{}}
\def\l@subsubsection{\@tocline{3}{0pt}{5pc}{7pc}{}}
\makeatother

\begin{document}

\title[]{Depth-3 volume-law entanglement in many-body dynamics on graphs}

\author{Laura Shou$^{1,2}$}
\author{Amit Vikram$^{3}$}

\address{\normalfont$^1$Joint Quantum Institute, NIST/University of Maryland, College Park, MD 20742, USA}
\address{\normalfont$^2$Joint Center for Quantum Information and Computer Science,
NIST/University of Maryland, College Park, MD, 20742, USA}
\address{\normalfont$^3$Center for Theory of Quantum Matter, Department of Physics, University of Colorado, Boulder CO 80309, USA}

\begin{abstract}
We consider how fast volume-law and stronger levels of entanglement can emerge in random unitary quantum circuits and linear optical networks. We show that for $2$-local independent Haar random gates with all-to-all connectivity and average-case (i.e. ensemble-averaged) entanglement, one can obtain volume-law entanglement across all subsystem cuts in a constant circuit depth: 3. Additionally, for circuit geometries obtained from a family of bounded-degree graphs, we show that the depth for obtaining volume-law average-case R\'enyi-2 entropy across all subsystem cuts is determined by the isoperimetric constant of the graph for random qubit circuits, but by the spectral gap of the graph for random linear optical networks. From these results, we obtain a hierarchy of bounds on timescales associated with qualitatively different operational phenomena that emerge at successive levels of entanglement: the generation of extensive excitations in subsystems, the onset of macroscopic thermalization, and a strong degree of scrambling that allows for nearly isometric information transfer from a subsystem to its environment.
\end{abstract}

\maketitle

\tableofcontents

\section{Introduction}

Quantum entanglement is a resource for various quantum information processing tasks, including quantum teleportation, cryptography, metrology, communication, and computation, several of which exhibit a purported quantum advantage over classical protocols~\cite{NielsenChuang, HorodeckiEntanglementReview}. Quantum information is typically stored in many-body systems, such as a collection of qudits (finite local Hilbert space dimension) or bosonic modes (infinite local dimension), each of which we will refer to as a \textit{local site}. It is therefore of significant interest to determine how fast a given degree of entanglement between subsystems containing several local sites can be generated by different forms of quantum dynamics. On intuitive grounds, the rate of entanglement generation depends on two broad factors: (1) the \textit{connectivity} of interactions i.e. how many (and which) local sites interact at a given time, and (2) the complexity of a single interaction i.e. how well it transfers information between the participating local sites. In this picture, it is widely expected~\cite{HaydenPreskill, SekinoSusskind, LucasReview} that placing interactions on the edges of highly connected graphs maximizes the first factor, and allowing each interaction to be as random as possible plausibly maximizes the second in a generic sense. Therefore, the fastest modes of entanglement generation are believed to be best represented by models of local random dynamics on highly connected graphs.

Both for analytical solvability and for compatibility with quantum simulation platforms~\cite{arute2019quantum, moses2023race, QuantumSimulationReview2024} and optical platforms~\cite{reck1994experimental,madsen2022quantum} that can naturally apply a discrete set of quantum gates, it is convenient to focus on discrete-time dynamics, represented by circuits made up of gates acting on a few local sites at a time\footnote{This makes our present considerations largely different in setting from the question of fast entanglement generation in Hamiltonian systems without structural constraints~\cite{dynamicalqspeedlimit, vikram2026proof}, which however we will return to in Sec.~\ref{sec:mechanisms}.}. For the specific kinds of local sites we have in mind, two forms of circuit dynamics are of interest: random unitary circuits~\cite{fisher2023random} for qudits, where each pair (or more) of qudits interacts via a random unitary gate, and random linear optical networks~\cite{carolan2015universal,zhang2021entanglement,shou2026entanglement} for the interactions of bosonic modes, each on the edges of a graph. Further specifics of these categories of systems are described in Sec.~\ref{sec:setup}. Despite the qualitative expectation that these circuits characterize the fastest forms of entanglement generation, there is much about this process that is not quantitatively understood in general terms.

Existing results for random unitary circuits involving $n$ qudits have recently focused on the formation of $\epsilon$-approximate designs~\cite{HarrowLow, ChaosComplexityRMT, ChaosComplexityDesign, schuster2025strong} --- circuit ensembles that resemble global Haar random unitaries in their finite moments to resolution $\epsilon$ --- which brings with it the implication of (near-) maximal entanglement as witnessed by finite-order measures (R\'{e}nyi entropies~\cite{HorodeckiEntanglementReview}). However, design bounds are not optimal for entanglement generation in subsystems: most subsystems may see near-maximal entanglement well before an ensemble of random unitary circuits even forms a $2$-design.
Further, forming a design with \textit{finite} resolution is not sufficient to constrain entanglement in subsystems whose size scales with $n$; for a subsystem $A$ of size $|A| < n/2$, one needs to form a design with $\epsilon = \exp(-\Omega(|A|))$ resolution. 

Several previous works on designs have focused on what have been called \textit{non-deterministic} architectures~\cite{belkin2024approximate}, where gate locations are randomly altered between time steps. Early bounds~\cite{ODPGenericEntanglement, HarrowLow} suggest an $O(n^2)$ depth for maximal entanglement in such architectures, where each layer contains only a single gate. For deterministic architectures (including circuits on a fixed graph with time-periodic gate locations and connectivity), the best \textit{general-architecture} random circuit depth bounds known to us only scale at best as $[O(n) + O(\log(1/\epsilon))]$ (and in more restricted special circuits~\cite{schuster2025random} without ancillas $\log(n/\epsilon)$) as motivated from $1$-dimensional brickwork architectures, as in \cite{belkin2024approximate}.
Nevertheless, for arbitrary $k$-local random unitary circuits (i.e. each gate acts on $k$ qudits) with finite $k$, an intuitive ``information scrambling'' argument\footnote{Here, we are not referring directly to an argument for a lower bound on scrambling time~\cite{SekinoSusskind, HaydenPreskill, BentsenGuLucasScrambling, LucasReview}, but to the expectation of this argument being saturated by random well-connected circuits that comes along with it.} shows that information spreading takes a time of about $O(\log n)$, since it takes at least this many steps for one qubit to interact with an extensive number of other qubits \cite{SekinoSusskind,HaydenPreskill}. This argument, though originally offered for non-deterministic architectures, does not appear to face significant obstacles in a purported generalization to deterministic architectures. Moreover, in \textit{extensive} Hamiltonian systems with sparse connectivity~\cite{BentsenGuLucasScrambling}, it can be motivated that entanglement in a subsystem $A$ may approach maximality over an $O(\log |A|)$ timescale.
It is therefore worth examining whether more direct determinations of entanglement generation can be made for such random unitary circuits on a fixed graph, including how its rate depends on the structure of the graph.

Separately, for random linear optical networks, a diffusive growth of entanglement was characterized for brickwork architectures \cite{zhang2021entanglement,shou2026entanglement}, which implies a polynomially divergent depth required for maximal entanglement generation. However, in more connected graphs, entanglement within a constant factor of the maximum can be obtained in logarithmic depths~\cite{shou2026log,shou2026entanglement}. This motivates the question of optimal entanglement generation rates with generic connectivity.

\vspace{2mm}
In this paper, with a view towards increasing our quantitative understanding of entanglement generation on graphs, we consider the dependence of the rates of entanglement generation on graph connectivity. We are interested in three successive levels of entanglement in arbitrary subsystems (associated with different operational consequences, see Sec.~\ref{sec:op}): volume-law entanglement (entropy proportional to subsystem size), near-maximal entanglement entropy with fixed relative error (associated with macroscopic thermalization), and with fixed absolute error (associated with information scrambling).

For qudits, we will essentially show that all three levels of entanglement generation are at least as fast as a characteristic timescale $\beta$ set solely by the connectivity properties of the graph, where the first two levels of entanglement can be attained in finite depth (no size dependence) on expander graphs, and the third in a depth that scales logarithmically with the \textit{subsystem} size. For bosons, we will show that linear optical networks can again attain volume-law entanglement in finite-depth on expander graphs. As a special but drastic case, we will show that on Ramanujan graphs, which are expander graphs with the strongest mixing properties (largest spectral gap), one can construct a family of circuits on $n$ qudits/modes with all-to-all $2$-local independent Haar random gates, and which generates volume-law average-case entanglement across \emph{all} subsystem cuts in constant depth 3(!).

While the random qubit circuits and linear optical networks will achieve this volume-law entanglement in depth 3 using the same circuit connectivity pattern corresponding to an expander graph, we show they can behave quite differently on general graphs. For average-case volume-law entanglement across all subsystem cuts, we will show that the random qubit circuit depths scale as $1/h(G)$ for $h(G)$ the isoperimetric or edge expansion constant of the graph, while random linear optical network depths scale as $1/\Delta(G)$ for $\Delta(G)$ the spectral gap of the graph. 
For expander graphs, the isoperimetric constant and spectral gap are both constant, leading to the same constant-order bounds. For general graphs, the isoperimetric constant and spectral gap can differ, though are related through Cheeger inequalities \cite{cheeger1970lower}. The brickwork circuit geometry exhibits a large order gap between the isoperimetric constant and spectral gap, reflecting the large gap between ballistic growth of entanglement for random quantum circuits \cite{nahum2017quantum}, and diffusive growth for random linear optical networks \cite{shou2026entanglement}. The isoperimetric constant vs spectral gap scalings for the two different physical systems provides a unified explanation of the depth-3 expander results, brickwork entanglement differences \cite{nahum2017quantum,zhang2021entanglement,shou2026entanglement}, and hypercube geometry behavior \cite{go2024exploring,shou2026log}.


\subsection{Set-up}
\label{sec:setup}

\begin{figure}[htb]
\begin{tikzpicture}[scale=.5,baseline=(current bounding box.center)]
\def\rcol{gray!30}
\def\spacing{1.4cm}
\def\depth{4cm}
\begin{scope}[{Circle}-{Circle},shorten >=-2pt, shorten <=-2pt, line width =.8] 
\draw[fill=\rcol,color=\rcol] (-.25,.5) rectangle (.75,-5.5); 
\begin{scope}[xshift=3mm]
\draw (0,0)--(0,-1);
\draw (0,-2)--(0,-3);
\draw (0,-4)--(0,-5);
\node[above] at (0,.5) {$\pi_1$};
\end{scope}
\begin{scope}[xshift=\spacing] 
\draw[fill=\rcol,color=\rcol] (-.25,.5) rectangle (1,-5.5); 
\draw (0,0)--(0,-3);
\draw[xshift=4mm] (0,-1)--(0,-4);
\draw[xshift=8mm] (0,-2)--(0,-5);
\node[above] at (.3,.5) {$\pi_2$};
\end{scope}
\begin{scope}[xshift={2*\spacing+3mm}] 
\draw[fill=\rcol,color=\rcol] (-.25,.5) rectangle (.75,-5.5); 
\draw (0,0)--(0,-5);
\draw[xshift=4mm] (0,-1)--(0,-2);
\draw[xshift=4mm] (0,-3)--(0,-4);
\node[above] at (.2,.5) {$\pi_3$};
\end{scope}
\end{scope}
\foreach\mode [evaluate=\mode as \mp using int(\mode+1)] in {0,...,5}{
\draw (-.3,-\mode)--(\depth,-\mode);
\node[left] at (-.3,-\mode) {$\mp$};
}
\draw[->] (-.3,-6)--(\depth,-6) node[right] {$t$};
\end{tikzpicture}
\qquad\qquad
\begin{tikzpicture}[scale=1, baseline=(current bounding box.center)]
\draw (0,0)--(2,0)--(0,-1)--(2,-1)--(0,-2)--(2,-2);
\draw (0,0)--(2,-1);
\draw (0,-1)--(2,-2);
\draw (0,0)--(2,-2);
\draw (0,-2)--(2,0);
\foreach \vertex in {(0,0),(0,-1),(0,-2)}{
\draw[fill=black] \vertex circle (2pt);
\draw[fill=black,xshift=2cm] \vertex circle (2pt);
}
\node[left] at (0,0) {$1$};
\node[left] at (0,-1) {$3$};
\node[left] at (0,-2) {$5$};
\node[right] at (2,0) {$2$};
\node[right] at (2,-1) {$4$};
\node[right] at (2,-2) {$6$};
\end{tikzpicture}
\caption{An example circuit geometry on $6$ qudits/modes (left) corresponding to a single cycle for the utility graph $K_{3,3}$ (right).
To form a random quantum circuit or linear optical unitary given a circuit drawing, we apply an appropriate Haar random gate across the two qubits or modes paired together. All gates for a given pairing $\pi_t$ can be applied in parallel, forming a single layer of the circuit. The depth of the circuit will be the number of individual layers. Note that while we draw the qudit circuits and linear optical networks with the same kind of circuit drawings, the two models are very different physical systems.}\label{fig:circuit}
\end{figure}
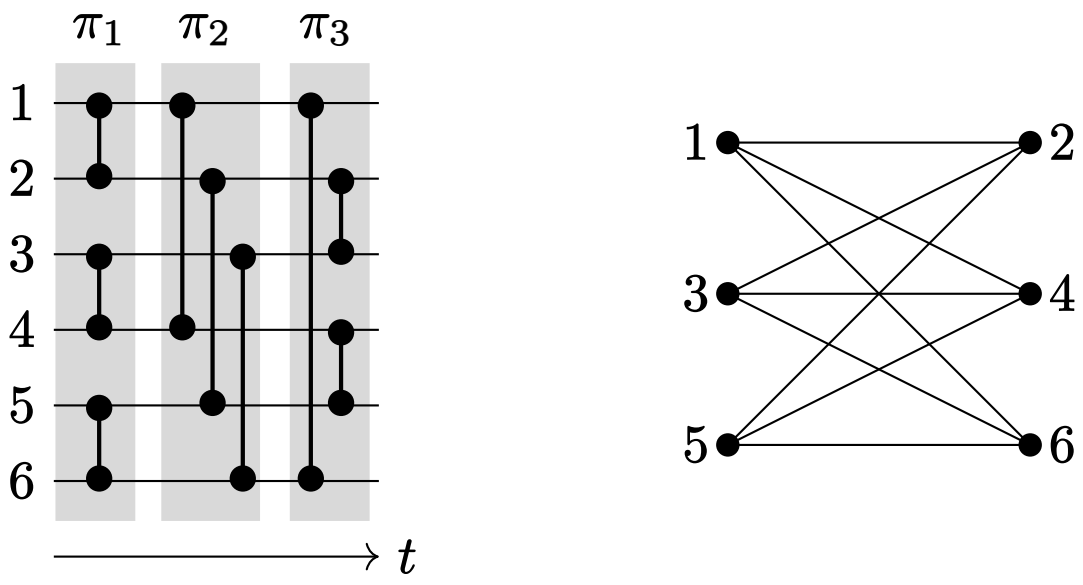

We briefly describe the set-up for the random quantum circuits and linear optical networks, with more details provided in Section~\ref{subsec:circuits}.
By a random quantum circuit or random qudit circuit, we mean a random $q^n\times q^n$ unitary $U$ acting on the Hilbert space $(\C^q)^{\otimes n}$ of $n$ qudits with local Hilbert space dimension $q$. We will take the circuit $U$ to be formed from a sequence of 2-local gates drawn independently from Haar measure on $\U(q^2)$ and acting on a choice of two qudits. The circuit geometry will be specified by a sequence of pairings $\pi_1,\pi_2,\ldots$, one for each layer of the circuit. Each $\pi_t$ partitions $\{1,\ldots,n\}$ into sets of size 1 or 2, and applies a Haar random $\U(q^2)$ matrix across the subspace corresponding to two paired qubits (Figure~\ref{fig:circuit}). Since different pairs in the pairing are disjoint, all these gates can be applied in parallel, and are considered as a single layer in the circuit. The full circuit unitary is then the product of the unitaries for each of the layers. We constrain the entanglement generated in subsystems by the action of this unitary on arbitrary product states.

For a random bosonic linear optical network on $n$ modes, we consider a random $n\times n$ passive linear optical unitary $U$, describing a network of random beamsplitters and phaseshifters, or beamsplitter-phaseshifter combinations. The unitary $U$ is built from a collection of independent random Haar $\U(2)$ matrices representing random beamsplitter-phaseshifters. The circuit geometry is also specified by a sequence of pairings $\pi_1,\pi_2,\ldots$, with a Haar random $\U(2)$ matrix applied across two modes paired together. Each layer $\pi_t$ applies independent Haar $\U(2)$ matrices across all the paired modes in parallel, and a random phaseshifter to singletons (Figure~\ref{fig:circuit}). The full linear optical unitary is the product of the unitary for each of the layers.
For entanglement, we consider the ensemble-averaged R\'enyi-2 entropy corresponding to a subset $A$ of the modes, and starting from an initial Gaussian state with all modes equally squeezed with squeezing parameter $s>0$. (More generally, we can consider average-case entanglement with unequally squeezed modes with minimum squeezing $s:=\min_i\{s_i\}>0$ \cite{shou2026anticoncentration}.)
Note in this setting, by volume-law entanglement, we mean entanglement which scales with the number of modes in the subsystem $A$.

We will typically consider circuit geometries corresponding to connected graphs. Given a graph $G$, one can form a circuit, with qubits/modes corresponding to vertices of $G$, and by applying gates corresponding to each edge in $G$ (Figure~\ref{fig:circuit}). A single cycle of the circuit consists of the layers needed to fully implement all the edges in $G$, and then the cycle pattern repeats. For random circuits and linear optical networks coming from graphs, the gates in each layer are always drawn independently of all other gates and layers.
By Vizing's theorem \cite[Theorem 5.3.2]{diestel2005book}, one needs at most $D+1$ circuit layers per cycle, and bipartite graphs can be implemented with only $D$ layers \cite[Proposition 5.3.1]{diestel2005book}. 
Whenever we discuss a quantum circuit corresponding to a graph, we will generally assume the circuit geometry is implemented with the minimal $D$ or $D+1$ layers for a single circuit cycle.

We emphasize, in short, that our graph connectivity is time-periodic, but our gates are chosen independently from a $2$-site Haar ensemble in each layer.

\subsection{Main results}
Our first main result shows that for both random qudit circuits and random bosonic linear optical networks, one can construct a circuit geometry (corresponding to a specific family of expander graphs) so that average-case volume-law entanglement across all subsystem cuts occurs at depth 3. We state the results for R\'enyi-2 entropy, but they immediately apply to the von Neumann entanglement entropy by monotonicity.

\begin{thm}[volume-law in depth 3]\label{thm:main3}
There is a constant $c>0$ and a circuit family on a sequence of $n\to\infty$ vertices so that for any depth $T\ge3$, the average-case R\'enyi-2 entropy for both the corresponding random qudit circuit on $n$ qudits and random linear optical network on $n$ modes satisfy
\begin{align}\label{eqn:vl3}
\E_U S_2(U;A)\ge c|A|,\quad\text{across all subsystem cuts $A\subseteq\{1,\ldots,n\}$, $|A|\le n/2$}.
\end{align}
For random qudit circuits with local Hilbert space dimension $q$, one can take $c=\frac{3-2\sqrt{2}}{6}\log\left(\frac{q^2+1}{2q}\right)$.
For random linear optical networks, one can take $c=\frac{3-2\sqrt{2}}{288}\log\cosh(2s)$, though we make no attempt to optimize the constant.

Additionally, one cannot obtain the property \eqref{eqn:vl3} with $c>0$ in any depth 2 circuit.
\end{thm}

In addition to the depth being constant, it is perhaps a priori surprising that the same depth is required for qudit and bosonic circuits. 
As previously mentioned, for the brickwall circuit, entanglement growth in random qudit and boson circuits is very different, with the former having linear growth \cite{nahum2017quantum} and the latter having slower diffusive growth \cite{zhang2021entanglement,shou2026entanglement}. These two different graph examples, along with a hypercube example \cite{go2024exploring,shou2026log}, suggest the following for the depth required for average-case volume-law entanglement in all subsystems:
For random qudit circuits, the depth required is $\propto 1/${edge expansion factor of the graph}. For random linear optical networks, the depth is $\propto 1/${spectral gap of the classical simple random walk on the graph}. This is consistent with examples of expander geometry (constant depth for both), brickwall ($\Theta(n)$ for qudit, $\Theta(n^2)$ for linear optical network), and hypercube ($\Theta(\log n)$ for linear optical network). We show this holds for general graph families with bounded degree.
\begin{thm}[qudit vs bosonic circuits]\label{thm:main-h}
Consider the circuit geometries corresponding to a family of connected graphs of maximum degree at most $D$, with a single cycle of the circuit consisting of at most $D+1$ layers. Let $U$ be a random quantum circuit or linear optical network of depth $T$ on $n$ qudits/modes, and let $S_2(U;A)$ denote the R\'enyi-2 entropy corresponding to a subsystem $A$. We are interested in the depth at which
\begin{align}\label{eqn:vl}
\E_U S_2(U;A)\ge c|A|,\quad\text{across all subsystem cuts $A\subseteq\{1,\ldots,n\}$, $|A|\le n/2$},
\end{align}
for some constant $c=c(D,s)>0$.
Let $h(G_n)$ denote the isoperimetric constant of a graph $G_n$ on $n$ vertices, and let $\Delta(G_n)$ denote the spectral gap, defined in Section~\ref{subsec:graphs}. Then:
\begin{enumerate}[(i)]
\item For random quantum circuits, \eqref{eqn:vl} holds at depth $\Omega(1/h(G_n))$.
\item For random linear optical networks, \eqref{eqn:vl} holds at depth $\Omega(1/\Delta(G_n))$.
\end{enumerate}
Moreover, the depth scalings in (i) and (ii) are sharp: the earliest depths where \eqref{eqn:vl} can hold are $\Theta(1/h(G_n))$ and $\Theta(1/\Delta(G_n))$, respectively.
\end{thm}
We give some general intuition for the above theorem. For random qudit circuits in the large $q\to\infty$ limit, the minimum-cut picture \cite{nahum2017quantum} provides an upper bound on the rate of entanglement growth, which suggests that connectivity properties of the circuit geometry or graph should play a role in entanglement properties of random quantum circuits. 
Later works identify bottlenecks and the isoperimetric constant as limits to entanglement growth on graphs in both unitary circuits and Hamiltonian models \cite{eldredge2020entanglement,harrow2021separation,devulapalli2026}, including obtaining results which upper bound the rate of entanglement growth in such systems.
On the other hand, for random passive linear optical networks, the bosons are known to undergo a kind of random walk \cite{zhang2021entanglement,shou2026entanglement}. Instead of following the isoperimetric constant as for random quantum circuits, Theorem~\ref{thm:main-h} shows the volume-law entanglement depth follows the spectral gap scaling, which governs random walk relaxation or mixing times. As we discuss in Section~\ref{subsec:graphs}, the isoperimetric constant and the spectral gap can exhibit different scalings, though are related via Cheeger's inequality \cite{cheeger1970lower}. 
We also note that while an earlier condition for large average-case entanglement involved the spectral gap \cite{shou2026entanglement}, it was non-optimal and could not obtain a constant-depth condition.

We emphasize that Theorems~\ref{thm:main3} and \ref{thm:main-h} apply to \emph{all} subsystem cuts, for a fixed circuit geometry, and for all considered initial input states.
In contrast, if one allows randomizing over the graph connectivity as done in some early random quantum circuit considerations \cite{HaydenPreskill, SekinoSusskind,brown2012scrambling}, then it is much easier to generate large average-case entanglement, since and one does not have to consider ``worst-case'' subsystems (in certain set-ups, averaging over the connectivity is equivalent to randomizing over the choice of subsystem $A$). Here, we must consider all, including worst-case, subsystem cuts for a fixed graph structure, which requires a much stronger statement about the entangling properties of the circuit. 
We also mention that preparing a \emph{single} highly-entangled state using a fixed circuit geometry is yet a separate question from the entanglement generation considered here.
For example, highly-entangled graph states on expander graphs or random regular graphs (which are expanders with high probability) can be prepared with a constant depth $\mathrm{CZ}$ circuit \cite{hein2004multiparty,cam2026entanglement}, but as this is only specified for a particular input state $|+\rangle^{\otimes n}$ (the circuit generates no entanglement for e.g. a $Z$ basis input state), it does not characterize the general entanglement generation considered here for random quantum circuits, which applies to arbitrary product states.

Finally, we consider near-maximal entanglement for random qudit circuits. Since at large depths, the random unitary $U$ should look Haar, we expect a Page-type correction \cite{page1993average} for extensive subsystem sizes. This is reflected in the following result. Note that for subsystem sizes $|A|=o(n)$, the correction term is $o(1)$ and the theorem gives near maximal entanglement.
\begin{thm}[near-maximal qudit entanglement]
Consider random qudit circuits corresponding to a family of connected graphs with bounded maximum degree $D$ as in Theorem~\ref{thm:main-h}, and let $0<\varepsilon<1$.
For depths scaling as $\Omega_{D,q}(\lceil h(G_n)^{-1}\log(1/\varepsilon)\rceil)$, we have
\begin{align}
\E_U S_2(U;A)&\ge (1-\varepsilon)|A|\log q-\log(1+q^{-(1-\varepsilon)(n-2|A|)}),
\end{align}
across any subsystem cut $A\subseteq\{1,\ldots,n\}$, $|A|\le n/2$.
\end{thm}

We also consider typical entanglement in Section~\ref{subsec:typicality} for random qudit circuits (Theorem~\ref{thm:rqc-typicality}), and in Section~\ref{subsec:lon-typicality} for random linear optical networks (Corollary~\ref{cor:lon-typicality}). Along the way, for random linear optical networks we prove a concentration inequality (Theorem~\ref{thm:lon-concentration}) for $S_2(U;A)$ at low depths.

\subsection{Outline and notation}

The rest of this paper is organized as follows.
\begin{itemize}
\item In Section~\ref{sec:background}, we review background and preliminaries.
\item In Section~\ref{sec:rqc}, we prove the main results for random quantum circuits.
\item In Section~\ref{sec:lon}, we prove the main results for random linear optical networks.
\item In Section~\ref{sec:op}, we discuss operational consequences for different regimes of entanglement.
\item In Section~\ref{sec:mechanisms}, we discuss implications for the mechanisms of fast entanglement generation on graphs, and point out questions that are yet to be satisfactorily resolved to our knowledge.
\end{itemize}

Throughout this paper, generic constants $C,C',c,c',\ldots$ may change from line to line. 
We also make use of standard asymptotic notation $o,O,\Theta,\Omega,\omega$, with subscripts in e.g. $\Omega_{D,q}$ emphasizing that the implicit constants may depend on the listed $D,q$.

The number of individual layers in a circuit is the circuit depth $t$ or $T$. For circuit geometries obtained from applying gates to edges in a graph, a single cycle consists of the $L$ layers required to implement all the edges once.
The number of cycles is denoted by $r$, so the depth for $r$ cycles is $t=rL$.

\section{Background and preliminaries}\label{sec:background}

\subsection{Entanglement in qudit and linear optical circuits}\label{subsec:circuits}
In this section, we provide further details, definitions, and background for entanglement in quantum circuits and linear optical networks. For further references, see for example \cite{fisher2023random,Serafini2017Quantum-Continu}.
For a density matrix $\rho$ on $\mathcal H=\mathcal H_A\otimes \mathcal H_B$, the R\'enyi-$\alpha$ entropy for the subsystem $A$ is $S_\alpha:=\frac{1}{1-\alpha}\log\Tr\rho_A^\alpha$, where $\rho_A:=\Tr_{B}\rho$ is the reduced density matrix for $A$. The limit $\alpha\to1$ of the R\'enyi-$\alpha$ entropy gives the von Neumann or entanglement entropy $S_1=-\Tr(\rho_A\log\rho_A)$.

For qudit circuits, we start with any initial product state $|\psi\rangle=\bigotimes_{i=1}^n|\psi_i\rangle\in (\C^q)^{\otimes n}$. We evolve the state by the unitary matrix $U$, and then calculate the R\'enyi-2 entropy for the final state $\rho=U|\psi\rangle\langle \psi|U^\dagger$.

For random linear optical networks, the Hilbert space is bosonic Fock space, and we start with a Gaussian state with all modes equally squeezed with squeezing parameter $s>0$, given as $|\psi\rangle=\bigotimes_{i=1}^ne^{\frac12s((a_i^\dagger)^2-a_i^2)}|0\rangle_i$. As noted previously, we could also consider nonzero unequal squeezing parameters $s_i$ and take $s=\min_i\{s_i\}>0$ using the comparison inequality in \cite{shou2026anticoncentration}.
For simplicity, we stick with equal squeezing parameters $s_i=s>0$. We evolve according to the linear optical unitary $U$. For Gaussian states, the R\'enyi-2 entropy of the reduced state can be written in terms of the $2|A|\times 2|A|$ covariance matrix \cite{Serafini2017Quantum-Continu}. A power series expansion from \cite{iosue2023page} then gives the formula
\begin{align}\label{eqn:S2-lon}
S_2(U;A)&=\sum_{\ell=1}^\infty\frac{\tanh^{2\ell}(2s)}{2\ell}(|A|-\Tr W^\ell),
\end{align}
for $W:=\Pi_A UU^T\Pi_A\bar U\bar U^T\Pi_A$, for $\Pi_A$ the $n\times n$ projection matrix onto the subsystem $A$.

\subsection{Graph background}\label{subsec:graphs}
In this section, we review some definitions and results from spectral graph theory. For further references, see for example \cite{diestel2005book,chung1997spectral}.
A graph $G=(V,E)$ consists of a set of vertices $V$ and a set of edges $E$, with each edge given by a pair of vertices. If vertices $x$ and $y$ are connected by an edge, we may write $x\sim y$.
For a subset of vertices $A$ in $G=(V,E)$, let $\partial A:=\{\{x,y\}\in E:x\in A,y\not\in A\}$ be the boundary of $A$. The isoperimetric constant, also called the edge expansion or Cheeger constant\footnote{The normalizations for all of these quantities varies in the literature; in this paper we will always mean the formula for $h(G)$ given here. Note this is closely related to the bottleneck ratio for a Markov chain \cite[\S7]{levin2009book}, up to normalizations.}, is 
\begin{align}
h(G):=\min\left\{\frac{|\partial A|}{|A|}:0<|A|\le n/2\right\}.
\end{align}
This measures how well-connected the graph is and whether it has any bottlenecks (which would give a small $h(G)$). 

To define the spectral gap, let $A_G$ be the adjacency matrix of the graph $G$, defined for vertices $x,y$ as $\langle x|A_G|y\rangle=1$ if $x\sim y$ and 0 otherwise. For $D_G=\op{diag}(d_v)$ the diagonal matrix consisting of the degrees of the vertices, define the transition probability matrix $P_G:=D_G^{-1}A_G$, which describes simple random walk (SRW) on $G$. The transition probability matrix $P_G$ has largest eigenvalue 1 and a second largest eigenvalue $\lambda_2(P_G)$. The spectral gap is $\Delta(G):=1-\lambda_2(P_G)$.
As a consequence of Cheeger's inequality \cite{cheeger1970lower}, for a graph with vertex degrees between 1 and $D$, $\frac{h(G)^2}{2D^2}\le\Delta(G)\le 2h(G)$ \cite{barlow2017book}. For $d$-regular graphs, the upper bound can be strengthened to $\Delta(G)\le \frac{2h(G)}{d}$.
The spectral gap controls the mixing rate of the classical simple random walk on the graph \cite[\S12]{levin2009book}, and so we see that both $h(G)$ and $\Delta(G)$, while they may scale differently within the Cheeger inequality bounds, have a relation to classical walk speed limits.

The transition matrix $P_G$ and probabilistic Laplacian $I-P_G$ are self-adjoint with respect to an inner product weighted by the vertex degree, but sometimes it is more convenient to consider the combinatorial Laplacian $D_G-A_G$, which is symmetric with respect to the usual (unweighted) inner product. By using the min-max theorem for the appropriate inner products, we get for a graph with vertex degrees between 1 and $D$,
\begin{align}\label{eqn:sg-bound}
\Delta(G)\le \lambda(D_G-A_G)\le D\Delta(G),
\end{align}
where $\lambda(D_G-A_G)$ is the first nonzero eigenvalue of $D_G-A_G$. Note the constant vector $\oneb$ is the zero eigenvector.
The adjacency matrix also satisfies the unweighted Dirichlet energy form property $\langle f|(D_G-A_G)|f\rangle=\frac12\sum_{x\sim y}|f(x)-f(y)|^2$.

The fastest mixing classical random walks on (bounded degree) graphs occur on expander graphs, which for our purposes here will be families of $d$-regular graphs with $h(G)$ bounded from below by a nonzero constant. Equivalently, they have a constant spectral gap. For fixed degree $d$, expander graphs are sparse, as the degree is fixed but the number of vertices grows, but nevertheless they have strong connectivity properties leading to rapid mixing of the classical walk.
A $d$-regular graph is Ramanujan if all nontrivial eigenvalues of its adjacency matrix lie between $\pm2\sqrt{d-1}$; these are expanders with the largest possible (asymptotic) spectral gap.
\cite{marcus2015interlacing} showed the existence of $d$-regular bipartite Ramanujan graphs for any $d\ge3$. 

For Ramanujan graphs, $\Delta(G)\ge\frac{d-2\sqrt{d-1}}{d}$, and Cheeger's inequality implies
\begin{align}\label{eqn:cheeger-ramanujan}
h(G)&\ge \frac{d-2\sqrt{d-1}}{2}.
\end{align}

In terms of the circuit implementation, by Vizing's theorem \cite[Theorem 5.3.2]{diestel2005book}, a graph with maximum degree $D$ can be implemented as a circuit with $D+1$ layers.
For bipartite graphs however, K\"onig's edge-coloring theorem \cite[Proposition 5.3.1]{diestel2005book} allows for implementing with only $D$ layers.
In particular, $3$-regular bipartite Ramanujan graphs can be implemented in circuit depth 3.

\section{Random quantum circuits}\label{sec:rqc}

In this section, we prove the main results for random qubit circuits.

\begin{thm}[volume-law entanglement]\label{thm:rqc3}
Let the local Hilbert space dimension be $q\ge2$, and let $G_n$ be a graph with $n$ vertices and edge expansion coefficient $h(G_n)$. Consider a random circuit with geometry $G_n$, with independent $\U(q^2)$ gates drawn from Haar measure.
Let $L(G_n)$ be the number of layers in a single cycle of the circuit. 
Then for any initial product state $|\psi\rangle=\otimes_{i=1}^n|\psi_i\rangle\in (\C^q)^{\otimes n}$, any subsystem $A\subseteq\{1,\ldots,n\}$, and any depth $T\ge L(G_n) \lceil L(G_n)/h(G_n)\rceil$,
\begin{align}\label{eqn:lowerbound}
\E_U S_2(\rho_\subs(U))&\ge \frac12\log\left(\frac{q^2+1}{2q}\right)\min(|\subs|,n-|\subs|).
\end{align}
Additionally, if $\E_U S_2(U;A)\ge c|A|$ for all subsystems $A$ with $|A|\le n/2$ after $r$ cycles in the circuit, then 
\begin{align}\label{eqn:r-lower}
r\ge \frac{c}{2h(G_n)\log q}.
\end{align}
\end{thm}

\begin{rmk}
\begin{enumerate}
\item For a sequence of bounded degree graphs, $L(G)\le D+1$, and the above gives depth $T=\Theta(h(G_n)^{-1})$ for average-case volume law entanglement across all cuts.
\item More generally, the theorem holds when the random gates are drawn independently from any distribution on $\U(q^2)$ which is an exact unitary 2-design, since the proof does not involve any higher moments. For qubits $q=2$, this case includes random Clifford gates \cite{dankert2009exact}.
\end{enumerate}
\end{rmk}

As a corollary of the proof method of Theorem~\ref{thm:rqc3}, we will also obtain
\begin{cor}[depth-3 volume-law entanglement]\label{cor:depth3}
For any depth $T\ge3$, the random quantum circuit on the degree 3 bipartite Ramanujan graphs from \cite{marcus2015interlacing} satisfies average-case volume-law entanglement
\begin{align}\label{eqn:lower1}
\E_U S_2(\rho_\subs(U))&\ge \frac{3-2\sqrt{2}}{6}\log\left(\frac{q^2+1}{2q}\right)\min(|\subs|,n-|\subs|),
\end{align}
across any subsystem $A\subseteq\{1,\ldots,n\}$.

Moreover, this cannot hold for any depth-2 circuit. For any depth-2 circuit (random or not) and any $k\le n/2$, there is a subsystem $A$ of size $|A|=k$ so that for all $\alpha\ge0$,
\begin{align}\label{eqn:depth2}
S_\alpha(\rho_\subs(U))&\le S_0(\rho_\subs(U))\le  4\log q.
\end{align}
\end{cor}

More generally, for $G_n$ any family of $d$-regular expander graphs on $n$ vertices, we obtain average-case volume-law entanglement across all subsystem cuts as $n\to\infty$, in constant circuit depth $d$ or $d+1$.

To prove \eqref{eqn:lowerbound}, it will suffice to prove an upper bound on the purity $\gamma_\subs(U):=\Tr\rho_\subs(U)^2$, since this will imply a lower bound on the entanglement using Jensen's inequality via
\begin{align}\label{eqn:jensen-log}
\E S_2(\rho_\subs(U))=\E(-\log \gamma_\subs(U))\ge -\log \E \gamma_\subs(U).
\end{align}
In the following lemma, we note that $\E\gamma_A(U)$ is related to a random edge process on the graph (Figure~\ref{fig:rqc-classical}), which was previously considered for random quantum circuits in Refs.~\cite{hamma2012quantum,dalzell2022random} to study purity and anticoncentration. We state the following convenient form, including the proof for completeness.

\begin{lem}[classical process]\label{lem:purity}
Consider the set-up of Theorem~\ref{thm:rqc3}, with a random circuit $U$ of depth $T$ layers, and pairings $\pi_1,\ldots,\pi_T$. Define a sequence of sets $S_t\subseteq\{1,\ldots,n\}$ for $t=T,T-1\ldots,2,1$ as follows. Set $S_{T}=\subs$. Form a random $S_{t-1}$ from $S_t$ using the following procedure: For each edge $\{a,b\}\in\pi_t$ with $a\in S_t,b\not\in S_t$, with equal probability either remove $a$, or add $b$. (Figure~\ref{fig:rqc-classical}.) Define $b_t:=|\partial_{\pi_t}S_t|$ the number of edges which cross $S_t$, and $\mathcal N_T:=\sum_{t=1}^{T}b_t$ the random variable which gives the total number of crossings of the $S_t$'s. Then
\begin{align}\label{eqn:classical}
\E_U \gamma_\subs(U)&= \E\left[\left(\frac{2q}{q^2+1}\right)^{\mathcal N_T}\right].
\end{align}
\end{lem}
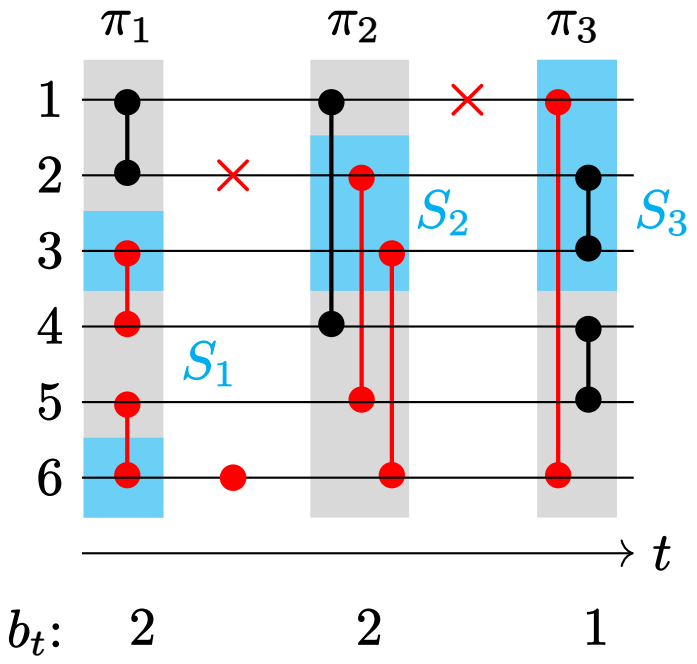
\begin{figure}[tb]
\begin{tikzpicture}[scale=.5]
\def\rcol{gray!30}
\def\scol{cyan!50}
\def\spacing{1.4cm}
\def\depth{7cm}
\begin{scope}[{Circle}-{Circle},shorten >=-2pt, shorten <=-2pt, line width =.8] 
\draw[fill=\rcol,color=\rcol] (-.25,.5) rectangle (.75,-5.5); 
\draw[fill=\scol,color=\scol] (-.25,-1.5) rectangle (.75,-2.5);
\draw[fill=\scol,color=\scol] (-.25,-4.5) rectangle (.75,-5.5);
\node[cyan,right] at (.75,-3.5) {$S_1$};
\node[below] at (0.5,-6.5) {$2$};
\begin{scope}[xshift=3mm]
\draw (0,0)--(0,-1);
\draw[red] (0,-2)--(0,-3);
\draw[red] (0,-4)--(0,-5);
\node[above] at (0,.5) {$\pi_1$};
\end{scope}
\begin{scope}[xshift=3cm] 
\draw[fill=\rcol,color=\rcol] (-.25,.5) rectangle (1,-5.5); 
\draw[fill=\scol,color=\scol] (-.25,-.5) rectangle (1,-2.5); 
\node[cyan,right] at (.85,-1.5) {$S_2$};
\node[below] at (0.5,-6.5) {$2$};
\draw (0,0)--(0,-3);
\draw[xshift=4mm,red] (0,-1)--(0,-4);
\draw[xshift=8mm,red] (0,-2)--(0,-5);
\node[above] at (.3,.5) {$\pi_2$};
\end{scope}
\begin{scope}[xshift=6cm] 
\draw[fill=\rcol,color=\rcol] (-.25,.5) rectangle (.75,-5.5); 
\draw[fill=\scol,color=\scol] (-.25,.5) rectangle (.75,-2.5); 
\node[cyan,right] at (.75,-1.5) {$S_3$};
\node[below] at (0.5,-6.5) {$1$};
\draw[red] (0,0)--(0,-5);
\draw[xshift=4mm] (0,-1)--(0,-2);
\draw[xshift=4mm] (0,-3)--(0,-4);
\node[above] at (.2,.5) {$\pi_3$};
\end{scope}
\end{scope}
\foreach\mode [evaluate=\mode as \mp using int(\mode+1)] in {0,...,5}{
\draw (-.3,-\mode)--(\depth,-\mode);
\node[left] at (-.3,-\mode) {$\mp$};
}
\draw[->] (-.3,-6)--(\depth,-6) node[right] {$t$};
\node[below left] at (-.3,-6.5) {$b_t$:};
\node[red] at (4.8,0) {\Large$\times$};
\node[red] at (1.7,-1) {\Large$\times$};
\fill[red] (1.7,-5) circle (5pt);
\end{tikzpicture}
\caption{A random trajectory $S_3,S_2,S_1$ through one cycle of the classical edge process described in Lemma~\ref{lem:purity}. Starting from the right-most circuit layer $t=3$ and $S_3=\{1,2,3\}$, we consider all edges in $\pi_t$ which cross $S_t$ (shown in red). For each crossing edge, either the endpoint in $S_t$ is removed ($\times$), or the endpoint not in $S_t$ is added ($\bullet$), to form $S_{t-1}$.}\label{fig:rqc-classical}
\end{figure}
\begin{proof}
We use the following standard swap relation for $\gamma_A(U)=\Tr\rho_A(U)^2$ \cite{hastings2010measuring}.
For a Hilbert space $\mathcal H$, let $F:\mathcal H\otimes\mathcal H\to\mathcal H\otimes\mathcal H$ be the swap operator which sends $|\phi\rangle\otimes|\psi\rangle\mapsto|\psi\rangle\otimes|\phi\rangle$. Then for operators $X,Y$ on $\mathcal H$, we see that $\Tr_{\mathcal H}(XY)=\Tr_{\mathcal H\otimes\mathcal H}((X\otimes Y)F)$. 
Letting $F_A$ denote the swap operator applied to every site in $A$, then
\begin{align*}
\gamma_\subs(U)=\Tr\rho_\subs(U)^2&=\Tr[\rho_A(U)^{\otimes2}F_A]\\
&=\Tr[(U\rho_0 U^\dagger)^{\otimes 2}F_\subs]
=\Tr[\rho_0^{\otimes2}(U^\dagger)^{\otimes2}F_AU^{\otimes2}],\numberthis\label{eqn:purity-replica}
\end{align*}
where in the second line, we extended $F_A$ to $\mathcal H\otimes\mathcal H$ by the identity off of $A$, and also used the partial trace over $(A^c)^{\otimes2}$.
Equation~\eqref{eqn:purity-replica} indicates that time evolution of the circuit corresponds to sending $F_A\mapsto (U^\dagger)^{\otimes2}F_AU^{\otimes2}$. Since $U$ is a product of independent random $\U(q^2)$ gates, we can evaluate the expectation of $\E[(U^\dagger)^{\otimes2}F_AU^{\otimes2}]$ one gate at a time, starting from the last gate in the circuit, which is the innermost gate in the conjugation.

For an edge $e=\{a,b\}$ and Haar random gate $U_e\in\U(q^2)$ across $e$, define the 2-copy Haar twirl
\begin{align}
\mathcal T_e(X):=\E[(U_e^\dagger)^{\otimes2}XU_e^{\otimes2}]=\int_{\U(q^2)}(U_e^\dagger)^{\otimes2}XU_e^{\otimes2}\,dU_e,
\end{align}
where $U_e$ (and thus $\mathcal T_e$) acts as the identity outside of the coordinates in $e=\{a,b\}$.
Evaluating $\E[(U^\dagger)^{\otimes2}F_AU^{\otimes2}]$ then consists of repeatedly applying Haar twirls $\mathcal T_e$ to $F_A$ in backwards order of the circuit gates. 
For a set $S\subseteq\{1,\ldots,n\}$, writing $F_S=F_{S\setminus e}F_{S\cap e}$, we see that $\mathcal T_e$ acts trivially on $F_{S\setminus\{e\}}$, and so to evaluate $\mathcal T_e(F_S)$ we only need to consider $F_{S\cap\{e\}}$.
There are three cases:
\begin{enumerate}
\item If $e=\{a,b\}\in S^c$, then $\mathcal T_e(F_S)=F_S$ since $F_S$ is the identity on $S^c$.
\item If $e=\{a,b\}\in S$, then $\mathcal T_e(F_S)=F_S$ again, since $\mathcal T_e(F_S)=F_{S\setminus e}\E[(U_e^\dagger)^{\otimes2}F_eU_e^{\otimes2}]=F_{S\setminus e}F_e$, since $F_e=F_aF_b$ commutes with $U_e^{\otimes2}$.
\item Across an edge $e=\{a,b\}$ with $a\in S$, $b\not\in S$, Haar integration \cite[Eq.~(2)]{shtanko2020classical} gives
\begin{align}\label{eqn:split}
\twirl_{\{a,b\}}(F_S)&=\frac{2q}{q^2+1}\left(\frac12F_{S\setminus\{a\}}+\frac12F_{S\cup\{b\}}\right).
\end{align}
This describes the random procedure of either removing $a$, or adding $b$, with equal probabilities, along with a damping factor $2q/(q^2+1)$. We acquire this damping factor every time we cross such a crossing edge/cut.
\end{enumerate}

Iterating through all the gates and letting $\mathcal N_T$ be the number of crossing edges encountered, as in the theorem statement, we obtain for $\rho_0=|\psi\rangle\langle\psi|$,
\begin{align*}
\E_U\gamma_\subs(U)&=\E_U\Tr[\rho_0^{\otimes2}(U^\dagger)^{\otimes2}F_AU^{\otimes2}]\\
&=\E\left[\left(\frac{2q}{q^2+1}\right)^{\mathcal N_T}\langle \psi^{\otimes 2}|F_{S_0}|\psi^{\otimes 2}\rangle\right]
=\E\left[\left(\frac{2q}{q^2+1}\right)^{\mathcal N_T}\right],\numberthis\label{eqn:nt}
\end{align*}
since $\langle \psi^{\otimes 2}|F_{S_0}|\psi^{\otimes 2}\rangle=1$ for a product state $|\psi\rangle=\otimes_{i=1}^n|\psi_i\rangle$ as $F_S|\psi^{\otimes2}\rangle=|\psi^{\otimes2}\rangle$.
\end{proof}

\begin{proof}[Proof of Theorem~\ref{thm:rqc3}]
We want to lower bound $\mathcal N_T$ in Lemma~\ref{lem:purity} by relating it to $|\partial S|$, which we will relate to the $|\partial_{\pi_t}S|$'s.
Let $L$ denote the number of layers in a single cycle of the circuit. 
Starting from a subset $S_L:=S\subseteq\{1,\ldots,n\}$, consider the random sets $S_t$, $t=L,L-1,\ldots,2,1$, obtained by iterating backwards $L$ layers in the classical process described in Lemma~\ref{lem:purity}.
Let $S_t\triangle S_{t-1}$ denote the symmetric difference between sets $S_t$ and $S_{t-1}$. Then $b_t\equiv|\partial_{\pi_t}S_t|=|S_t\triangle S_{t-1}|$ since the edges in $\pi_t$ are disjoint.
Since $b_t$ gives the change between the $S_t$'s, this implies for a set $S=S_L$,
\begin{align}
|\partial_{\pi_{L-k}}S|\le |\partial_{\pi_{L-k}}S_{L-k}|+b_{L-k+1}+\cdots+b_L=\sum_{t=L-k}^Lb_t\le \mathcal N_{\mathrm{cycle}},
\end{align}
for $\mathcal N_{\mathrm{cycle}}=\sum_{t=1}^Lb_t$ the random variable which counts the total number of crossings of the $S_t$'s in a length $L$ cycle, as used in Lemma~\ref{lem:purity}.
Let $\partial S$ denote the size of the boundary of $S$ in $G$. Then for any starting set $S$, along a single backwards cycle iteration,
\begin{align}
|\partial S|&\le \sum_{t=1}^L|\partial_{\pi_t}S|\le L\mathcal N_{\mathrm{cycle}},
\quad\Longrightarrow\quad
\mathcal N_{\mathrm{cycle}}\ge \frac1L|\partial S|.\label{eqn:ncycle}
\end{align}

For a depth-$T$ circuit, we start with $S_T:=A$, and may assume without loss of generality that $|A|\le n/2$. By definition of $h(G)$, for any subset $S$ we have
\begin{align}\label{eqn:partialS}
|\partial S|\ge h(G)\min(|S|,|S^c|).
\end{align}
We want to lower bound $\mathcal N_T\ge \mathcal N_{T,t}:=b_T+\cdots+b_{t}$, for $b_t=|\partial_{\pi_t}S_t|$. For any single (deterministic) trajectory of the sets $(S_t)$, we observe the following: If at any $t$, $N_{T,t}\ge|A|/2$, then we will be done. If instead $\mathcal N_{T,t}<|A|/2$, then we have made fewer than $|A|/2$ changes in $S_t$ membership so far, and so $|S_{t-1}|\ge |A|/2$ and also $|S_{t-1}^c|\ge|A|/2$. In this case, \eqref{eqn:ncycle} and \eqref{eqn:partialS} imply
\begin{align*}
\mathcal N_{T,t-L}
&\ge \mathcal N_{T,t}+\frac1L|\partial S_{t-1}|\ge\mathcal N_{T,t}+ \frac{h(G)|A|}{2L}.\numberthis\label{eqn:1cycle}
\end{align*}
In other words, iterating back one cycle contributes at least $\frac{h(G)|A|}{2L}$ to $\mathcal N_T$. Iterating back $\left\lceil\frac{L}{h(G)}\right\rceil$ cycles, we then see that for any trajectory of sets $(S_t)$, we have
\begin{align}
\mathcal N_T\ge \frac{|A|}{2}.
\end{align}
Applying Lemma~\ref{lem:purity} and Jensen's inequality \eqref{eqn:jensen-log} then gives \eqref{eqn:lowerbound}.

The depth requirement \eqref{eqn:r-lower} follows from a standard Schmidt rank argument \cite{nahum2017quantum}, using $S_2(U;A)\le S_0(U;A)=\log\op{rank}\rho_A$. For any subsystem $A$, each gate in $U$ crossing the cut across $A$ can contribute at most $2\log q$ to $S_0(U;A)$, so a single cycle of the circuit can contribute at most $2|\partial A|\log q$, and $r$ cycles at most $2r|\partial A|\log q$. Choose $A$ so that $|\partial A|=h(G)|A|$. If $\E S_2(U;A)\ge c|A|=c|\partial A|/h(G)$, then we obtain \eqref{eqn:r-lower}.
\end{proof}

\begin{proof}[Proof of Corollary~\ref{cor:depth3}]
We follow the proof of Theorem~\ref{thm:rqc3} above up through \eqref{eqn:partialS}.
From there, we simply iterate back one cycle to obtain $\mathcal N_T\ge \frac{h(G)}{L(G)}\min(|A|,n-|A|)$.
Lemma~\ref{lem:purity} and \eqref{eqn:jensen-log} then imply
\begin{align}\label{eqn:s23}
\E_U S_2(\rho_\subs(U))\ge-\log \E_U\gamma_\subs(U)&\ge \frac{h(G)}{L(G)}\log\left(\frac{q^2+1}{2q}\right)\min(|\subs|,n-|\subs|).
\end{align}
Taking $d=3$ in \eqref{eqn:cheeger-ramanujan} gives the precise constants in \eqref{eqn:lower1}.

For depth $2$ circuits, the associated graph of the circuit has vertices of degree at most 2, so consists of connected components $C_1,C_2,\ldots,C_m$, which are an isolated vertex, a path, or a cycle. Take $|A|=\lfloor n/2\rfloor$ chosen by adding $C_1$, $C_2$, up to some $C_s$ where we may have to take only part of the vertices in $C_s$, which we take adjacent. Then $|\partial A|\le 2$, and we obtain from the Schmidt rank argument $S_2(U;A)\le S_0(U;A)\le 4\log q$.
\end{proof}

\begin{thm}[near-maximal entanglement]\label{thm:nearmax}
Let $m(A):=\min(|A|,n-|A|)$, and let $C_q:=\frac{2\log q}{\log((q^2+1)/(2q))}$.
Then for any $0<\varepsilon<1$ and depth $T\ge L(G)\left\lceil C_q\frac{L(G)}{h(G)}\log\frac1\varepsilon\right\rceil$,
\begin{align}
\E S_2(U)&\ge (1-\varepsilon)m(A)\log q-\log(1+q^{-(1-\varepsilon)(n-2m(A))}),
\end{align}
across any subsystem cut $A\subseteq\{1,\ldots,n\}$. 
\end{thm}

\begin{proof}[Proof of Theorem~\ref{thm:nearmax}]
For a subset $S$, let $p_r(S):=\E\Tr\rho_S(r)^2$ be the expected purity after $r$ circuit cycles (depth $T=rL$), and set $m(S):=\min(|S|,n-|S|)$.
Recall from \eqref{eqn:ncycle} and \eqref{eqn:partialS}, we have the 1-cycle estimate 
\begin{align}\label{eqn:p1}
p_1(S)\le \E\left[\left(\frac{2q}{q^2+1}\right)^{\mathcal N_{\mathrm{cycle}}}\right]\le \left(\frac{2q}{q^2+1}\right)^{\frac{h(G)}{L(G)}m(S)}.
\end{align}
More generally, for $p_{r+1}(S)$, we can iterate backwards with \eqref{eqn:classical} one circuit cycle to obtain the iterative relation
\begin{align}\label{eqn:pr}
p_{r+1}(S)&=\sum_\omega2^{-\mathcal N_{\mathrm{cycle}}(\omega)}\left(\frac{2q}{q^2+1}\right)^{\mathcal N_{\mathrm{cycle}}(\omega)}p_r(S_\omega),
\end{align}
where $\omega$ represents a single deterministic trajectory of the random process described by \eqref{eqn:split} across one cycle (i.e. a sequence of remove or add across the crossing edges), and $S_\omega$ the resulting changed set.
Motivated by \eqref{eqn:p1}, we would like to bound $p_r(S)$ by something like $q^{-am(S)}$ for some $a=a_r$, but by considering sets with size $|S|=n/2$, it turns out to be better to try for a bound proportional to $q^{-a|S|}+q^{-a(n-|S|)}$ for $0\le a\le1$; more precisely, we will show $p_r(S)\le B_{a_r}(S)$, for some $a_r\uparrow 1$ and
\begin{align}\label{eqn:Ba}
B_a(S):=\frac{q^{-a|S|}+q^{-a(n-|S|)}}{q^{-an}+1},
\end{align}
with the denominator chosen for normalization $B_a(\emptyset)=B_a([n])=1$.
Using \eqref{eqn:pr}, we thus want to show
\begin{align}\label{eqn:pb}
p_{r+1}(S)\le\sum_\omega\left(\frac{q}{q^2+1}\right)^{\mathcal N_{\mathrm{cycle}}(\omega)}B_{a_r}(S_\omega)\le B_{a_{r+1}}(S),\quad\text{for some }a_{r+1}>a_r,
\end{align}
and then analyze behavior of $a_{r+1}$ towards $1$.
Letting $R$ denote $S_\omega$, we consider what happens to the terms $q^{-a|R|}$ and $q^{-a(n-|R|)}$ in $B_a(R)$ under the 1-cycle iteration described in \eqref{eqn:pb}.
Starting with $f_a(R):=q^{-a|R|}$, we consider how to evaluate $\sum_\omega\left(\frac{q}{q^2+1}\right)^{\mathcal N_{\mathrm{cycle}}(\omega)}f_a(R)$. Only the crossing edges in the cycle can change anything.
For such a crossing edge $\{a,b\}$ with $a\in R$ and $b\not\in R$, the two resolutions described by \eqref{eqn:split} are $R_-:=R\setminus\{a\}$ and $R_+:=R\cup\{b\}$. We have
\begin{align}
f_a(R_-)=q^af_a(R),\quad f_a(R_+)=q^{-a}f_a(R).
\end{align}
For any fixed 1-cycle trajectory $\omega$ changing $S$ to $S_\omega$, let $\mathcal N_-(\omega)$ be the number of resolutions which remove a point, and $\mathcal N_+(\omega)$ the number which add a point. Then we see
\begin{align}
f_a(S_\omega)&=f_a(S)q^{a\mathcal N_-(\omega)}q^{-a\mathcal N_+(\omega)}.
\end{align}
Since $\mathcal N_{\mathrm{cycle}}(\omega)=\mathcal N_-(\omega)+\mathcal N_+(\omega)$, we then have
\begin{align*}
\sum_\omega\left(\frac{q}{q^2+1}\right)^{\mathcal N_{\mathrm{cycle}}(\omega)}f_a(S_\omega)&=f_a(S)\sum_\omega \left(\frac{q}{q^2+1}\right)^{\mathcal N_{\mathrm{cycle}}(\omega)}q^{a\mathcal N_-(\omega)}q^{-a\mathcal N_+(\omega)}\\
&=f_a(S)\sum_\omega\left(\frac{q(q^a+q^{-a})}{q^2+1}\right)^{\mathcal N_{\mathrm{cycle}}(\omega)}\left(\frac{q^a}{q^a+q^{-a}}\right)^{\mathcal N_-(\omega)}\left(\frac{q^{-a}}{q^a+q^{-a}}\right)^{\mathcal N_+(\omega)}.\numberthis\label{eqn:pi}
\end{align*}
Letting $\pi_-:=\frac{q^{a}}{q^a+q^{-a}}$ and $\pi_+:=\frac{q^{-a}}{q^a+q^{-a}}$, which satisfy $\pi_-+\pi_+=1$, the term $\pi_-^{\mathcal N_-(\omega)}\pi_+^{\mathcal N_+(\omega)}$ in \eqref{eqn:pi} can then be viewed as the probability of obtaining $\omega$ from the classical edge-resolution process, but which removes a point with probability $\pi_-$ and adds a point with probability $\pi_+$.

Letting $\lambda(a):=\frac{q(q^a+q^{-a})}{q^2+1}$, we thus have
\begin{align}\label{eqn:q-lambda}
\sum_\omega\left(\frac{q}{q^2+1}\right)^{\mathcal N(\omega)}f_a(S_\omega)&=f_a(S)\E_{\pi}[\lambda(a)^{\mathcal N}].
\end{align}
Since $\lambda(a)\le1$ and $\mathcal N\ge\frac{h(G)}{L(G)}m(S)$ by \eqref{eqn:ncycle} and \eqref{eqn:partialS}, we obtain
\begin{align}
\sum_\omega\left(\frac{q}{q^2+1}\right)^{\mathcal N_{\mathrm{cycle}}(\omega)}q^{-a|S_\omega|}&\le q^{-a|S|}\lambda(a)^{\frac{h(G)}{L(G)}m(S)}.
\end{align}
Equation~\eqref{eqn:q-lambda} holds similarly for $\tilde f_a(S_\omega):=q^{-a(n-|S_\omega|)}$, so if $p_r(S)\le B_{a_r}(S)$ for all $S$, we obtain from \eqref{eqn:pb}
\begin{align}
p_{r+1}(S)&\le \lambda(a_r)^{\frac{h(G)}{L(G)}m(S)}B_{a_r}(S).
\end{align}
To relate this to $B_{a_r+\delta}(S)$, we prove for any $\delta\ge0$, that $B_{a+\delta}(S)\ge q^{-2\delta m(S)} B_{a}(S)$. This follows by writing $B_a(S)=\frac{\cosh(a(|S|-n/2)\log q)}{\cosh(\frac{an}{2}\log q)}$, and checking that $-\partial_a\log B_a(S)\le 2m(S)\log q$, using for example that $x\mapsto x\tanh x$ is $2$-Lipschitz. Thus we obtain
\begin{align}\label{eqn:pr-recursion}
p_{r+1}(S)\le B_{a_{r+1}}(S);\quad a_{r+1}:=a_r+\delta(a_r),\quad \delta(a_r):=\frac{h(G)}{2L(G)\log q}\log\frac{1}{\lambda(a_r)}.
\end{align}
We can check that $a_{r+1}\le1$, or just define $a_{r+1}=\min(1,a_r+\delta(a_r))$.

Now consider the sequence $(a_r)$ defined by $a_0=0$ and $a_{r+1}=\min(1,a_r+\delta(a_r))$. The base case inequality $r=0$ is trivially satisfied as $p_0(S)= B_{a_0}(S)=B_0(S)=1$, so \eqref{eqn:pr-recursion} holds for this sequence $(a_r)$.
We want to estimate how fast $a_r$ tends to $1$. For this, we want to lower bound $\delta(a_r)$. One can verify that $a\mapsto\log\lambda(a)$ is convex with endpoints $\log\lambda(0)=\log\frac{2q}{q^2+1}$ and $\log\lambda(1)=0$; thus for $0\le a\le1$,
\begin{align}
\log\frac{1}{\lambda(a)}&\ge(1-a)\log\left(\frac{q^2+1}{2q}\right).
\end{align}
We then immediately obtain a lower bound on $\delta(a)$ from the definition in \eqref{eqn:pr-recursion}, which implies $1-a_{r+1}\le (1-\gamma)(1-a_r)$ for $\gamma$ defined below, and then
\begin{align}\label{eqn:gamma}
1-a_r\le (1-\gamma)^r\le e^{-\gamma r},\quad\text{for}\quad \gamma:=\frac{h(G)}{2L(G)\log q}\log\left(\frac{q^2+1}{2q}\right).
\end{align}
Thus for the number of cycles $r\ge\frac1\gamma\log\frac1\varepsilon$, we have $1-a_r\le \varepsilon$.

One can show that $B_a(S)$ is decreasing in $a$, e.g.~by writing $B_a(S)=\frac{\cosh(a(|S|-n/2)\log q)}{\cosh(\frac{an}{2}\log q)}$ and taking logarithmic derivatives, to obtain
\begin{align}
p_r(S)&\le B_{a_r}(S)\le B_{1-\varepsilon}(S).
\end{align}
Dropping the denominator of $B_a(S)$, we can estimate
\begin{align*}
\log B_{1-\varepsilon}(S)&\le \log(q^{-(1-\varepsilon)m(S)}+q^{-(1-\varepsilon)(n-m(S))})\\
&=-(1-\varepsilon)m(S)\log q+\log(1+q^{-(1-\varepsilon)(n-2m(S))}).\numberthis\label{eqn:logB}
\end{align*}
Then for any $A$, we obtain by Jensen's inequality,
\begin{align}
\E S_2(U)&\ge -\log p_r(A)\ge (1-\varepsilon)m(A)\log q-\log(1+q^{-(1-\varepsilon)(n-2m(A))}).
\end{align}
\end{proof}

\subsection{Typicality}\label{subsec:typicality}
In this section, we prove the following result on typical R\'enyi-2 entropy, which follows quickly from the purity bound and Markov's inequality.

\begin{thm}[typicality]\label{thm:rqc-typicality}
Let $S_2(U;A)$ denote the R\'enyi-2 entropy across a subsystem $A\subseteq[n]$.
\begin{enumerate}[(i)]
\item 
Let $U$ be a random depth-$T$ unitary corresponding to a graph structure, and set
\begin{align}
Z(U):=2^{-n}\#\{A\subseteq[n]:S_2(U;A)\le (1-\varepsilon)m(A)\log q\}.
\end{align}
Then letting $\delta_\varepsilon:=\frac{1+q^{-\varepsilon/2}}{2}<1$, for depth $T\ge L(G)\left\lceil C_q\frac{L(G)}{h(G)}\log\frac{2}{\varepsilon}\right\rceil$,
\begin{align}\label{eqn:ztyp}
\P[Z(U)\ge \delta_\varepsilon^{n/2}]&\le 4\delta_\varepsilon^{n/2}.
\end{align}

\item Consider the degree-3 bipartite Ramanujan graph considered in Section~\ref{subsec:graphs}, and let $U$ be the depth-$T$ random circuit. Set
\begin{align}
Z_3(U):=2^{-n}\#\left\{A\subseteq[n]:S_2(U;A)\le \frac{3-2\sqrt{2}}{12}\log\left(\frac{q^2+1}{2q}\right)m(A)\right\},
\end{align}
and let $\delta:=\frac12\left[1+\left(\frac{2q}{q^2+1}\right)^{h/6}\right]<1$ for $h=\frac{3-2\sqrt{2}}{2}$. Then for $T\ge3$, i.e. at least 1 circuit cycle, we have
\begin{align}
\P[Z_3(U)>\delta^{n/2}]&\le 2\delta^{n/2}.
\end{align}
\end{enumerate}
\end{thm}
\begin{proof}
(i) The purity bound in \eqref{eqn:logB} with $\varepsilon/2$ gives that for $r\ge\frac{1}{\gamma}\log\frac{2}{\varepsilon}$,
\begin{align}
\E[\Tr\rho_A(U)^2]&\le 2e^{-(1-\varepsilon/2)m(A)\log q}.
\end{align}
For a single subset $A$, Markov's inequality with the above bound gives
\begin{align*}
\P[S_2(U;A)\le (1-\varepsilon)m(A)\log q] &=\P[\Tr\rho_A(U)^2\ge e^{-(1-\varepsilon)m(A)\log q}]\\
&\le e^{(1-\varepsilon)m(A)\log q}\,2e^{-(1-\varepsilon/2)m(A)\log q}\\
&\le 2q^{-\varepsilon m(A)/2}.\numberthis \label{eqn:ha-1}
\end{align*}
Using \eqref{eqn:ha-1}, we can estimate
\begin{align*}
\E Z(U)=2^{-n}\sum_{A\subseteq[n]}\P[S_2(U;A)\le (1-\varepsilon)m(A)\log q]&\le2^{-n}\sum_{A\subseteq[n]}2q^{-\varepsilon m(A)/2}.\numberthis
\end{align*}
Sorting by subset size $a=|A|$, we see
\begin{align}
\sum_{A\subseteq[n]}2q^{-\varepsilon m(A)/2}&=4\sum_{a=0}^{n/2}\binom{n}{a}q^{-\varepsilon a/2}
\le 4(1+q^{-\varepsilon/2})^n.
\end{align}
For $\delta=\frac{1+q^{-\varepsilon/2}}{2}<1$ and using Markov's inequality, we thus obtain
\begin{align}
\P[Z(U)\ge \delta^{n/2}]&\le 4\delta^{n/2},
\end{align}
proving \eqref{eqn:ztyp}.

(ii) Letting $h:=\frac{3-2\sqrt{2}}{2}$ from \eqref{eqn:cheeger-ramanujan}, we have the purity bound [see e.g.~\eqref{eqn:s23}] for any $T\ge3$,
\begin{align}
\E\Tr\rho_A^2&\le \left(\frac{2q}{q^2+1}\right)^{h m(A)/3}.
\end{align}
Letting $\xi:=\frac{h}{3}\log\left(\frac{q^2+1}{2q}\right)$, so that $\E\Tr\rho_A^2\le e^{-\xi m(A)}$, we have for a fixed subsystem $A$,
\begin{align}
\P[S_2(U;A)\le \xi m(A)/2]&=\P[\Tr\rho_A^2\ge e^{-\xi m(A)/2}]\le e^{-\xi m(A)/2}.
\end{align}
Simliar to the argument for (i), we can estimate
\begin{align*}
\E Z_3(U)&=2^{-n}\sum_{A\subseteq[n]}\P[S_2(U;A)\le \xi m(A)/2]\\
&\le 2^{-n}\sum_{A\subseteq[n]}e^{-\xi m(A)/2}
\le 2\left(\frac{1+e^{-\xi/2}}{2}\right)^n.\numberthis
\end{align*}
Letting $\delta=\frac{1+e^{-\xi/2}}{2}<1$ and using Markov's inequality, we thus obtain
\begin{align}
\P[Z_3(U)\ge \delta^{n/2}]&\le 2\delta^{n/2}.
\end{align}
\end{proof}

\section{Random linear optical networks}\label{sec:lon}

In this section, we prove the main results for random linear optical networks. 
We restate these as:
\begin{thm}\label{thm:lon}
Consider a random linear optical network corresponding to a family of graphs $G_n$ with bounded degree $D$. 
\begin{enumerate}[(i)]
\item There are constants $c_1,c_2$ so that for $r\ge c_1\Delta(G_n)^{-1}$ and any subsystem $A\subseteq\{1,\ldots,n\}$,
\begin{align}\label{eqn:vl-lon}
\E_U S_2(U;A)&\ge \frac{c_2|A|(n-|A|)}{n}\log\cosh(2s).
\end{align}
For the degree-3 bipartite Ramanujan graphs considered in Section~\ref{subsec:graphs}, the above holds at depth 3 and with $c_2=\frac{3-2\sqrt{2}}{144}$, though we make no attempt to optimze this constant.

\item Equation~\eqref{eqn:vl-lon} cannot hold in any circuit of depth $\le2$.
Also, if $\E_U S_2(U;A)\ge c|A|\log\cosh(2s)$ for all subsystems $A$ with $|A|\le n/2$ after $r$ cycles in the circuit, then 
we must have $r\ge\Omega(\Delta(G_n)^{-1})$.
\end{enumerate}
\end{thm}

To prove Theorem~\ref{thm:lon}, we will use the following 1- and 2-boson random walk relations for moments of $U$.

\begin{thm}[1-boson random walk {\cite[\S3]{shou2026entanglement}}]\label{thm:1bosonrw}
Given a circuit geometry described by a sequence of pairings $\pi_1,\pi_2,\ldots$, consider the classical random walk $Z_t$ on $n$ modes which at time $t$, transitions from $x$ to $x$ or $\pi_t(x)$ each with probability $1/2$. Let $U$ be the $t$-layer random linear optical unitary formed from independent Haar random blocks across each pair. Then
\begin{align}
\E|\langle x|U|y\rangle|^2&=\P_y[Z_t=x].
\end{align}
\end{thm}

\begin{thm}[2-boson random walk {\cite[Appendix~C]{shou2026entanglement}}]\label{thm:2bosonrw}
For any circuit geometry, let $Y_t=(Y_t^1,Y_t^2)\in[n]\times[n]$ be a 2-particle classical random walk through the circuit defined as follows. If $Y_{t-1}=(v,w)$ and $v,w$ are not in the same 2-mode beamsplitter in the layer described by $\pi_t$, then $Y_t^1$ and $Y_t^2$ evolve independently according to the 1-particle circuit walk. If $Y_{t-1}^1,Y_{t-1}^2$ enter the same beamsplitter connecting modes $\{a,b\}\in\pi_t$, then for any $x,y,v,w\in\{a,b\}$, the transition probabilities are
\begin{align}\label{eqn:walk2}
\P[Y_t=(x,y)|Y_{t-1}=(v,w)]&=\begin{cases}
\frac13,&x=y\\
\frac16,&x\ne y
\end{cases}.
\end{align}
Let $U$ be a random depth-$t$ linear optical unitary according to some circuit geometry.
Then in terms of the associated classical 2-boson walk $Y_t$,
\begin{align}\label{eqn:uut-2boson}
\E|\langle x|UU^T|y\rangle|^2&=\sum_{\alpha=1}^n\E[|U_{x\alpha}|^2|U_{y\alpha}|^2]=\sum_{\alpha=1}^n\P_{(\alpha,\alpha)}[Y_t=(x,y)].
\end{align}
and
\begin{align}
\E S_2(U)&\ge \frac12\sum_{\alpha=1}^n\P_{(\alpha,\alpha)}[Y_t\text{ split across }\subs|\subs^c]\log\cosh(2s)\label{eqn:s2-lowerbound-walk}\\
\E S_2(U)&\le \frac14\sum_{\alpha=1}^n\P_{(\alpha,\alpha)}[Y_t\text{ split across }\subs|\subs^c]\sinh^2(2s).\label{eqn:s2-upperbound}
\end{align}
\end{thm}

Let $Y_t=(Y_t^1,Y_t^2)$ be the 2-boson random walk described in Theorem~\ref{thm:2bosonrw}, and let $Z_t=(Z_t^1,Z_t^2)$ be two independent copies of the 1-boson random walk in Theorem~\ref{thm:1bosonrw}. We compare probabilities involving $Y_t$, which are used in the entanglement bounds, to probabilities involving $Z_t$, which are easier to estimate. Due to \eqref{eqn:s2-lowerbound-walk}, we are particularly interested in
\begin{align}\label{eqn:qy-qz}
Q_Y(t,A):=\sum_{\alpha=1}^n\P_{(\alpha,\alpha)}[Y_t^1\in A,Y_t^2\not\in A],\quad\text{and}\quad
Q_Z(t,A):=\sum_{\alpha=1}^n\P_{(\alpha,\alpha)}[Z_t^1\in A,Z_t^2\not\in A].
\end{align}
We first prove the comparison:
\begin{lem}\label{lem:yz-comparison}
For any set of fixed circuit layers and time $t$, and any $A\subseteq\{1,\ldots,n\}$,
\begin{align}
\frac23Q_Z(t,A)\le Q_Y(t,A)\le Q_Z(t,A).
\end{align}
\end{lem}
\begin{proof}
Note that using \eqref{eqn:uut-2boson}, we have
\begin{align}
\begin{aligned}
Q_Y(t,A)&=|A|-\sum_{\alpha=1}^n\sum_{x,y\in A}\E[|U_{x\alpha}|^2|U_{y\alpha}|^2],\quad Q_Z(t,A)=|A|-\sum_{\alpha=1}^n\sum_{x,y\in A}\P_\alpha[Z_t^1=x]\P_\alpha[Z_t^2=y].
\end{aligned}
\end{align}
Let $R_Y=R_Y(t)$ be the $n\times n$ matrix such that $\langle x|R_Y|y\rangle=\E|\langle x|UU^T|y\rangle|^2=\sum_\alpha \E[|U_{x\alpha}|^2|U_{y\alpha}|^2]$; explicitly, if $q^{(\alpha)}$ is the column vector defined by $q_{x}^{(\alpha)}:=|U_{x\alpha}|^2$, then $R_Y=\sum_\alpha\E[q^{(\alpha)}(q^{(\alpha)})^T]=\sum_\alpha\E|q^{(\alpha)}\rangle\langle q^{(\alpha)}|$.
Let $P_Z=P_Z(t)$ be the transition probability matrix for the 1-boson random walk at depth $t$, with the convention\footnote{Normally, one would take the transition matrix to be $\langle x|P_Z|\alpha\rangle=\P_x[Z_t^1=\alpha]$; we take the other convention to align with the unitary circuit structure, which acts first from the right.} $\langle x|P_Z|\alpha\rangle:=\P_\alpha[Z_t^1=x]=\E[q_x^{(\alpha)}]$.
Then for $\oneb_A$ the indicator function on $A$,
\begin{align}\label{eqn:qy-qz2}
Q_Y(t,A)=|A|-\langle\oneb_A|R_Y|\oneb_A\rangle,\quad Q_Z(t,A)=|A|-\langle\oneb_A|P_ZP_Z^T|\oneb_A\rangle.
\end{align}
We can now directly compare $R_Y$ and $P_ZP_Z^T$. We claim:
\begin{align}\label{eqn:pr-claim}
P_ZP_Z^T\le R_Y\le \frac13I+\frac23 P_ZP_Z^T.
\end{align}
The first inequality is immediate, since
\begin{align}
R_Y-P_ZP_Z^T=\sum_\alpha \E[q^{(\alpha)}(q^{(\alpha)})^T]-\E[q^{(\alpha)}]\E[(q^{(\alpha)})^T]=\sum_\alpha \op{Cov}(q^{(\alpha)},q^{(\alpha)})\ge0.
\end{align}

The second inequality we will prove by induction on the circuit depth $t$. For $t=0$, we have $R_Y(0)=P_ZP_Z^T(0)=I$. Now suppose $R_Y(t)\le \frac13I+\frac23P_Z(t)P_Z(t)^T$.
Let $p_{t+1}$ be the classical transition matrix for the $t$th circuit layer, i.e. $\langle x|p_{t+1}|y\rangle=\P[Z_{t+1}^1=x|Z_t^1=y]$, recalling the ordering convention we use to match the unitary circuit. Then 
\begin{align}\label{eqn:P-iterate}
P_Z(t+1)P_Z^T(t+1)= p_{t+1}P_Z(t)P_Z^T(t)p_{t+1}.
\end{align}
For $R_Y(t+1)$, let $\mathcal E_{t+1}$ be the set of edges $e=\{u,v\}$ in the $(t+1)$st circuit layer.
Consider applying a Haar random $\U(2)$ matrix $\omega$ across a single edge $e=\{u,v\}\in\mathcal E_{t+1}$, which multiplies the current unitary on the left, mixing rows $u$ and $v$, and forming a new unitary matrix $\tilde U$.
Since $\begin{pmatrix}\tilde U_{u\alpha}\\\tilde U_{v\alpha}\end{pmatrix}=\omega\begin{pmatrix}U_{u\alpha}\\ U_{v\alpha}\end{pmatrix}$ for any column $\alpha$, we see the multiplication preserves $r_\alpha:=|U_{u\alpha}|^2+|U_{v\alpha}|^2$ for any $\alpha$. The Haar random $\U(2)$ matrix $\omega$ can be parametrized as $\omega=e^{i\phi}\begin{bmatrix}e^{i\alpha}\cos\theta&-e^{i\beta}\sin\theta\\e^{-i\beta}\sin\theta&e^{-i\alpha}\cos\theta\end{bmatrix}$ for $\alpha,\beta,\phi\in[0,2\pi)$ independent uniform random, and $\theta=\arcsin\sqrt{\zeta}$ for $\zeta\in[0,1)$ independent uniform random.
Using invariance of Haar measure under unitary multiplication to consider $\omega\begin{pmatrix}\sqrt{r_\alpha}\\0\end{pmatrix}$ instead, we see that conditioned on $U$, 
\begin{align}
(|\tilde U_{u\alpha}|^2,|\tilde U_{v\alpha}|^2)\overset{d}{=}(r_\alpha X,r_\alpha (1-X)),\quad\text{for}\quad X\dsim\mathrm{Unif}[0,1].
\end{align}
We work on computing the new $\tilde R_Y=\sum_\alpha\E[\tilde q^{(\alpha)}(\tilde q^{(\alpha)})^T]$ by evaluating the conditional expectations
\begin{align}\label{eqn:new-sym}
\begin{aligned}
\E[\langle u|\tilde q^{(\alpha)}(\tilde q^{(\alpha)})^T|u\rangle|U]&=\E[|\tilde U_{u\alpha}|^4|U]=\E[r_\alpha ^2X^2|U]=\frac{r_\alpha ^2}{3},\\
\E[\langle u|\tilde q^{(\alpha)}(\tilde q^{(\alpha)})^T|v\rangle|U]&=\E[|\tilde U_{u\alpha}|^2|\tilde U_{v\alpha}|^2|U]=\E[r_\alpha ^2X(1-X)]=\frac{r_\alpha ^2}{6},\\
\E[\langle x|\tilde q^{(\alpha)}(\tilde q^{(\alpha)})^T|v\rangle|U]&=\E[|\tilde U_{x\alpha}|^2|\tilde U_{v\alpha}|^2|U]=|U_{x\alpha}|^2\frac{r_\alpha}{2} ,\quad x\not\in\{u,v\}.
\end{aligned}
\end{align}
In analogy to \eqref{eqn:P-iterate}, we want to relate the new $\tilde R_Y=\sum_\alpha\E[\tilde q^{(\alpha)}(\tilde q^{(\alpha)})^T]$ to $\tilde p R_Y\tilde p$ for $\tilde p$ the classical transition matrix for the gate on $\{u,v\}$, sothat $\tilde p$ is the identity except for a $2\times2$ block of $1/2$'s for the $\{u,v\}$ block.
Direct calculation shows $\langle u|\tilde pR_Y\tilde p|u\rangle=\langle u|\tilde pR_Y\tilde p|v\rangle=\frac14\langle u|R_Y|u\rangle+\frac14\langle v|R_Y|v\rangle+\frac12\langle u|R_Y|v\rangle$, along with $\langle x|\tilde pR_Y\tilde p|u\rangle=\frac12\langle x|R_Y|u\rangle+\frac12\langle x|R_Y|v\rangle$ for $x\not\in\{u,v\}$, and $\langle x|\tilde pR_Y\tilde p|y\rangle=\langle x|R_Y|y\rangle$ for $x,y\not\in\{u,v\}$. Comparing with \eqref{eqn:new-sym} then shows the $2\times2$ $\{u,v\}$ block of $\tilde R_Y$ is
\begin{align}
[\tilde R_Y]_{uv,uv}=\sum_\alpha\E[\tilde q^{(\alpha)}(\tilde q^{(\alpha)})^T]_{uv,uv}&=[\tilde p R_Y\tilde p]_{uv,uv}+\E\sum_\alpha\frac{r_\alpha^2}{12}\begin{pmatrix}1&-1\\-1&1\end{pmatrix}.
\end{align}
For any entry involving $x\not\in\{u,v\}$, $\tilde R_Y=\tilde p R_Y\tilde p$.
Since $r_\alpha=\langle u+v|q^{(\alpha)}\rangle$, this shows
\begin{align}
\tilde R_Y&= \tilde p R_Y\tilde p+\frac{1}{12}\langle u+v|R_Y|u+v\rangle|u-v\rangle\langle u-v|.
\end{align}

Thus considering all gates in the layer $t+1$, which act on pairs of disjoint vertices, we obtain
\begin{align*}
R_Y(t+1)&=p_{t+1}R_Y(t)p_{t+1}+\frac{1}{12}\sum_{\{u,v\}\in\mathcal E_{t+1}} \langle u+v|R_Y(t)|u+v\rangle|u-v\rangle\langle u-v|.\numberthis\label{eqn:recursion}
\end{align*}

Using the induction hypothesis for $t$ and that $\langle u+v|u+v\rangle=2$ and $\|P_Z\|\le1$, we see
\begin{align*}
\langle u+v|R_Y(t)|u+v\rangle&\le \frac13\langle u+v|u+v\rangle+\frac23\langle u+v|P_Z(t)P_Z(t)^T|u+v\rangle\le 2.\numberthis
\end{align*}
Noting that\footnote{For an unpaired (or self-paired) vertex $u$, we simply count $\{u,u\}\in\mathcal E_{t+1}$ as one term} $p_{t+1}=\frac12 I+\frac12\sum_{\{u,v\}\in\mathcal E_{t+1}} (|u\rangle\langle v|+|v\rangle\langle u|)$, we can evaluate $\sum_{\{u,v\}\in\mathcal E_{t+1}}|u-v\rangle\langle u-v|=2I-2p_{t+1}$.
Since also $p_{t+1}^2=p_{t+1}$, we get in total from \eqref{eqn:recursion}, the induction hypothesis, and \eqref{eqn:P-iterate},
\begin{align*}
R_Y(t+1)&\le \frac13p_{t+1}+\frac23P_Z(t+1)P_Z(t+1)^T+\frac16\sum_{\{u,v\}\in\mathcal E_{t+1}}|u-v\rangle\langle u-v|\\
&=\frac13I+\frac23P_Z(t+1)P_Z(t+1)^T,\numberthis
\end{align*}
proving \eqref{eqn:pr-claim}.
With \eqref{eqn:qy-qz2}, this implies the lemma.
\end{proof}

\begin{proof}[Proof of Theorem~\ref{thm:lon}(i)]
Due to Lemma~\ref{lem:yz-comparison}, it suffices to work with $Q_Z(t,A)$ from \eqref{eqn:qy-qz}, corresponding to the pair of independent 1-boson walks $Z_t=(Z_t^1,Z_t^2)$. Let $\sigma_2(P_Z)$ be the second-largest singular value of the single-particle transition matrix $P_Z=P_Z(t)$, given as $\sigma_2(P_Z)=\sup_{f\perp\oneb,f\ne0}\frac{\|P_Zf\|_2}{\|f\|_2}$.
We will bound $Q_Z(t,A)$ in terms of $\sigma_2(P_Z)$. 
For $k:=|A|$, write $\oneb_A=\frac{k}{n}\oneb+f$, for $f$ which is orthogonal to $\oneb$. From \eqref{eqn:qy-qz2}, we see
\begin{align*}
Q_Z(t,A)=k-\|P_Z^T\oneb_A\|_2^2&=k-\frac{k^2}{n}-\|P_Z^Tf\|_2^2\ge (1-\sigma_2(P_Z)^2)\frac{k(n-k)}{n}.\numberthis\label{eqn:qz-sigma}
\end{align*}
We relate $\sigma_2(P_Z)$ to the spectral gap $\Delta(G)$ of the simple random walk on the underlying graph $G$. For $P_1$ the transition matrix for a single cycle of $M$ layers, a comparison using the symmetrized walk\footnote{The argument is similar to \cite[Appendices A,C]{shou2026entanglement}. Letting $P_{\mathrm{sym}}=\frac12(P_1+P_1^T)$ be the transition matrix for the symmetrized 1-particle walk, we see $\langle x|P_{\mathrm{sym}}|y\rangle\ge2^{-M}$ for $x\sim y$ since in a single cycle, one can hold at the same vertex with probability $1/2$ and do a single jump between $x$ and $y$. Then using the Dirichlet energy form and \eqref{eqn:sg-bound} gives for $f\perp\oneb$ and $\|f\|_2=1$, $\langle f|(I-P_{\mathrm{sym}})|f\rangle\ge 2^{-M}\Delta(G)$. To relate to the non-symmetrized walk, we follow a similar argument as \cite[\S7]{chung2005laplacians} or \cite[Appendix A]{shou2026entanglement}. For holding probability $\alpha=2^{-M}$, write $P_1=\alpha I+(1-\alpha)Q$ for some transition matrix $Q$. Then for $\|f\|_2=1$, expanding shows $\|P_1f\|_2^2\le 1-2\alpha\langle f|(I-P_{\mathrm{sym}})|f\rangle$, which implies the desired bound.} shows $\sigma_2(P_1)^2\le1- 2\cdot 2^{-2M}\Delta(G)$. Since $P_1$ fixes $\oneb^\perp$, we have $\sigma_2(P_Z)=\sigma_2(P_1^r)=\|P_1^r|_{\oneb^\perp}\|=\|(P_1|_{\oneb^\perp})^r\|\le \sigma_2(P_1)^r$.

Consider $U$ with $r$ complete cycles, corresponding to $Mr$ layers.
Applying \eqref{eqn:s2-lowerbound-walk}, Lemma~\ref{lem:yz-comparison}, \eqref{eqn:qz-sigma}, and the above spectral gap relation, we obtain
\begin{align*}
\E S_2(U)&\ge Q_Y(t,A)\log\cosh(2s)\\
&\ge[1-(1-2\cdot 2^{-2M}\Delta(G))^r]\frac23\frac{k(n-k)}{n}\log\cosh(2s).\numberthis\label{eqn:s2-lon-final}
\end{align*}
Using $\log(1-x)\le -x$ shows it suffices to take $r\gtrsim\Delta(G)^{-1}$ to bound $[1-(1-2\cdot 2^{-2M}\Delta(G))^r]$ below by a numerical constant. For an expander graph, which has constant spectral gap, we can take $r=1$, corresponding to a single cycle.
\end{proof}

While Theorem~\ref{thm:lon} is intended for families of graphs with bounded degree, 
we can sometimes use intermediate results to consider other graphs. As planned to be discussed in \cite{shou2026log}, the machinery developed here can be used to prove a single-cycle bound for the hypercube geometry, using \eqref{eqn:qz-sigma} and the simple form of $P_Z$ for the random walk on the hypercube. This improves on the depth originally required for the hypercube circuit, at the cost of a smaller coefficient on the entanglement bound $\frac23\frac{|A|(n-|A|)}{n}\log\cosh(2s)$.

\begin{proof}[Proof of Theorem~\ref{thm:lon}(ii)]
We want to compare to the single particle walk again, which has transition matrix $P_Z=P_Z(T)$ at time $T$. If \eqref{eqn:vl-lon} holds, then using Lemma~\ref{lem:yz-comparison} and \eqref{eqn:s2-upperbound}, for any subsystem $A$,
\begin{align}
Q_Z(T,A)\frac12\sinh^2(2s)\ge\E S_2(U;A)\ge c|A|\log\cosh(2s),
\end{align}
where $Q_Z(T,A)$ is defined in \eqref{eqn:qy-qz} and satisfies $Q_Z(T,A)=\sum_{x\in A,y\not\in A} \langle x|P_ZP_Z^T|y\rangle$.

Cheeger's inequality \cite[\S13]{levin2009book} for the transition matrix $P_ZP_Z^T$ then gives for $\sigma_2(P_Z)$ the second largest singular value of $P_Z$,
\begin{align}\label{eqn:PZ-sv}
1-\sigma_2(P_Z)^2=1-\lambda_2(P_ZP_Z^T)&\ge\frac12\left(\min_{A:0<|A|\le n/2}\frac{1}{|A|}\sum_{x\in A,y\not\in A}\langle x|P_ZP_Z^T|y\rangle\right)^2\ge c_s.
\end{align}
Thus for depths $T$ such that \eqref{eqn:vl-lon} holds, the single particle walk grouped up to time $T$ has a constant spectral gap. 

Now we consider how many cycles we need for the single particle walk to reach this condition. If the transition matrix $P_1$ for a single cycle were symmetric, the result would be immediate. 
Since $P_Z=P_Z(T)$ is in general not symmetric, there is a bit more work.
Recall $\sigma_2(P_Z)=\sup_{f\perp 1,\|f\|_2=1}\|P_Zf\|_2$. Let $f_0$ with $\|f_0\|_2=1$ be an eigenvector for the first nonzero eigenvalue of the combinatorial Laplacian $D_G-A_G$, and let $P_t$ denote the classical transition matrix for the single layer $t$, which describes the walk which stays at its current position $x$ or switches to $\pi_t(x)$ with equal probabilities. 

Set $f_t:=P_tf_{t-1}$, so that $f_T=P_T\cdots P_1f_0=P_Zf_0$. We upper bound the gap $1-\sigma_2(P_Z)\le 1-\|P_Zf_0\|_2=1-\|f_T\|_2$ in terms of the number of complete cycles $r$. Using telescoping sums and that the $I-P_t$ are projections (but $P_Z$ may not be), we obtain
\begin{align*}
1-\|f_T\|_2^2\le 2(1-\Re\langle f_0|P_Z|f_0\rangle)&=2\Re\sum_{t=1}^T\langle(I-P_t)f_0,f_{t-1}-f_t\rangle\\
&\le 2\left(\sum_{t=1}^T\|(I-P_t)f_0\|_2^2\right)^{1/2}\left(\sum_{t=1}^T\|f_{t-1}-f_t\|_2^2\right)^{1/2}\\
&\le 2\left((r+1)\sum_{t=1}^M\sum_{x=1}^n\frac14|f_0(x)-f_0(\pi_t(x))|^2\right)^{1/2} (1-\|f_T\|_2^2)^{1/2}\\
&\lesssim \left(\frac{r}{2}\sum_{\{x,y\}\in E}|f_0(x)-f_0(y)|^2\right)^{1/2}\le \sqrt{r D\Delta_{\mathrm{SRW}}}=O(\sqrt{r\Delta_{\mathrm{SRW}}}),\numberthis
\end{align*}
using \eqref{eqn:sg-bound} and the Dirichlet form for the last inequality.
From \eqref{eqn:PZ-sv}, we thus have
\begin{align}
\frac{c_2}{2}\le 1-\sigma_2(P_Z)\le 1-\|f_T\|_2^2\lesssim\sqrt{r\Delta_{\mathrm{SRW}}},
\end{align}
which gives $r\ge\Omega(\Delta_{\mathrm{SRW}}^{-1})$.

For depth 2, consider the subsystem $A$ as in the depth-2 qudit case, which has $|\partial A|\le2$, so only at most 2 gates cross the subsystem cut. Then by the perturbation argument \eqref{eqn:S2-rank4bound}, we obtain $S_2(U;A)\le8\log\cosh(2s)$.
\end{proof}

\subsection{Concentration and typicality}\label{subsec:lon-typicality}
In this section, we prove the concentration inequality Theorem~\ref{thm:lon-concentration}, which implies a typicality result at shallow depths (Corollary~\ref{cor:lon-typicality}).

\begin{thm}[concentration]\label{thm:lon-concentration}
Consider a random linear optical network with independent random $\U(2)$ gates, drawn from any distribution.
Let $S_2(U;A)$ denote the R\'enyi-2 entropy across a subsystem $A\subset[n]$. Suppose $|A|\le n/2$, and denote by $g_A$ the number of gates in the backwards light cone of $A$. Then for every $t\ge0$,
\begin{align}
\P[|S_2(U;A)-\E S_2(U;A)|\ge t]&\le 2\exp\left(-\frac{t^2}{8g_A(\log\cosh 2s)^2}\right).
\end{align}
\end{thm}
\begin{proof}
We plan to apply McDiarmid's bounded differences inequality, viewing each random $\U(2)$ gate as a random variable input. 
For this we bound the maximum change produced in $S_2(U;A)$ by changing one gate. 
From \eqref{eqn:S2-lon}, write 
\begin{align*}
S_2(U;A)&=\sum_{\ell=1}^\infty\frac{\tanh^{2\ell}(2s)}{2\ell}\sum_{j=1}^{|A|}(1-\sigma_j(PUU^TP^T)^{2\ell})\\
&=\sum_{j=1}^{|A|}\frac12\log\left[\frac{1-\tanh^2(2s)\sigma_j(PUU^TP^T)^2}{1-\tanh^2(2s)}\right]=\sum_{j=1}^{|A|}g_s(\sigma_j(PUU^TP^T)),\numberthis
\end{align*}
for $g_s(x):=\frac12\log\frac{1-\tanh^2(2s)x^2}{1-\tanh^2(2s)}$, which is decreasing in $0\le x\le 1$.

Let $U$ and $U'$ be linear optical network unitaries which differ in exactly one gate, so we can write them as $U=VGW$ and $U'=VG'W$ for $G,G'$ representing embedded $2\times2$ gates, and $V,W$ unitaries representing the other gates. Letting $Z:=VG'G^\dagger V^\dagger$, so that $U'=ZU$, then
\begin{align*}
\rank(PU'U'^TP^T-PUU^TP^T)&\le\rank(U'U'^T-UU^T)\\
&=\rank(ZUU^TZ^T-ZUU^T+ZUU^T-UU^T)\\
&\le\rank(ZUU^T(Z^T-I))+\rank((Z-I)UU^T)\le 4,\numberthis
\end{align*}
since $\rank(Z-I)=\rank(G'G^\dagger-I)\le2$, as $G'G$ is an embedded $2\times2$ matrix.

Due to the small rank, the singular values of $X:=PUU^TP^T$ and $Y:=PU'U'^TP^T$, written in descending order, can be easily related using a Weyl interlacing inequality (see e.g.~\cite[\S III]{bhatia1997matrix}) $\sigma_{i+j-1}(X)\le \sigma_i(Y)+\sigma_j(X-Y)$ for $i+j\le |A|+1$. 
Since $\rank(X-Y)\le4$, then $\sigma_r(X-Y)=0$ for $r\ge5$, and the interlacing inequality implies 
\begin{align}
\sigma_{i+4}(X)\le \sigma_i(Y),\quad 1\le i\le|A|-4.
\end{align}
Since $g_s$ is decreasing, then $g_s(\sigma_i(Y))\le g_s(\sigma_{i+4}(X))$ for $1\le i\le|A|-4$, and bounding the other 4 terms by the maximum difference of $g_s$ gives
\begin{align}
\sum_{i=1}^{|A|}g_s(\sigma_i(Y))&\le\sum_{i=1}^{|A|}g_s(\sigma_i(X))+4(\max g_s-\min g_s).
\end{align}
The inequality holds with $X$ and $Y$ swapped, and $\max g_s-\min g_s=g_s(0)-g_s(1)=\log\cosh2s$.
Thus if $U$ and $U'$ differ in only one gate, we obtain
\begin{align}\label{eqn:S2-rank4bound}
|S_2(U;A)-S_2(U';A)|\le 4\log\cosh2s.
\end{align}

Only the gates in the backwards light cone of $A$ can affect $S_2(U;A)$; from \eqref{eqn:S2-lon}, $S_2(U;A)$ depends only on $P_AUU^TP_A^T=U_{A:}U_{A:}^T$, where $U_{A:}$ denotes the rows of $U$ corresponding to $A$, and is thus determined by the backwards light cone of $A$. 
Viewing these $g_A$ gates as the input random variables, each of which can change $S_2(U;A)$ by at most $4\log\cosh2s$, McDiarmid's bounded differences inequality \cite{mcdiarmid1989} (see e.g.~\cite[Theorem 2.9.1]{vershynin2018book}) gives
\begin{align}
\P[|S_2(U;A)-\E S_2(U;A)|\ge t]&\le 2\exp\left[-\frac{t^2}{8g_A(\log\cosh2s)^2}\right],
\end{align}
as desired.
\end{proof}

\begin{cor}[typicality]\label{cor:lon-typicality}
For $U$ a random depth-$T$ linear optical unitary, let $S_2(U;A)$ denote the R\'enyi-2 entropy across a subsystem $A\subseteq[n]$, and let $m_{T,|A|}:=\min\{nT/2,(2^T-1)|A|\}$ Suppose there is $\eta>0$ so that $\E S_2(U;A)\ge \eta|A|\log\cosh2s$ for all subsystems $A$. Let $0<\alpha<1$, and define
\begin{align}
Z_k(U):=\frac{1}{\binom{n}{k}}\#\{A\subseteq[n]:|A|=k,\;S_2(U;A)\le \alpha\E S_2(U;A)\}.
\end{align}
Then there is $c_{\alpha,\eta,s}>0$ so that for any $k=|A|\le n/2$,
\begin{align}\label{eqn:lon-ztypical}
\P[Z_k(U)\ge e^{-c_{\alpha,\eta,s} k^2/m_{T,k}}]&\le e^{-c_{\alpha,\eta,s} k^2/m_{T,k}}.
\end{align}
In particular, for the degree-3 bipartite Ramanujan graphs considered in Section~\ref{subsec:graphs}, at depth 3, we have for any $k\le n/2$ that $\P[Z_k(U)\ge e^{-ck}]\le e^{-ck}$.
\end{cor}
\begin{proof}
Note that $g_A\le\min\{nT/2,(2^T-1)|A|\}=m_{T,|A|}$.
Theorem~\ref{thm:lon-concentration} with $t=(1-\alpha)\E S_2(U;A)\ge (1-\alpha)\eta|A|\log\cosh 2s$ implies for any $A$ with $|A|=k$,
\begin{align}
\P[S_2(U;A)\le \alpha\E S_2(U;A)]&\le \exp\left[-\frac{(1-\alpha)^2\eta^2k^2}{8m_T}\right].
\end{align}
The right hand side bounds $\E Z_k$ from above, so Markov's inequality implies \eqref{eqn:lon-ztypical}.
\end{proof}

\section{Operational consequences}\label{sec:op}

Our results show that volume-law entanglement can be attained in arbitrarily large subsystems in a very short time. However, it is hard to verify volume law entanglement  operationally, requiring exponentially many measurements in the subsystem size~\cite{AndreasPurityRM}. Here, we discuss signatures of such a volume law that are more visible to various accessible measurements. We will also discuss stronger forms of near-maximal entanglement, which are also constrained by Theorem~\ref{thm:nearmax}, that are of interest in the context of scrambling. We will mainly focus on the case of qudits as their finite local site Hilbert space dimension makes these consequences convenient to discuss; bosons require additional considerations of accessible Hilbert space dimension that we do not explore here.

It is convenient to use the shorthand notation:
\begin{equation}
    S_{\max}(A) \equiv |A| \log q,
\end{equation}
which represents the maximum possible entropy for a subsystem $A$, with $S_2(\rho_A) \leq S_{\max}(A)$ for every $\rho_A$. Taking $|A|/n$ to be nominally fixed as $n \to \infty$, and focusing on leading order behavior for $|A|/n \ll 1$ (i.e. $A$ is a small but extensive subsystem), the main goal of this section is to illustrate a hierarchy of operational consequences in different regimes of entanglement $S_2(\rho_A)$:
\begin{enumerate}
    \item $S_2(\rho_A) \geq c S_{\max}(A)$ for any constant $c \in (0,1)$: Extensive fluctuations in macroscopic excitations, to a degree determined by $c$.
    \item $S_2(\rho_A) \geq (1-\epsilon) S_{\max}(A)$ for every $\epsilon \leq \epsilon_{\ast}(\delta)$ for $0 < \epsilon_{\ast}(\delta) \ll 1$: macroscopic thermalization of all macroscopic observables in $A$ to resolution $\delta > 0$, where we qualitatively expect that $\delta \ll 1$ and $\lim_{\delta \to 0} \epsilon_{\ast}(\delta) = 0$.
    \item $S_2 \geq S_{\max}(A) - \epsilon$ for some small $\epsilon > 0$: near-maximal scrambling, necessary for Hayden-Preskill type recovery~\cite{HaydenPreskill, YoshidaKitaev, scramblingSWAP} of $A$ after erasure (or, in principle, an arbitrary channel applied to $A$) from its complement.
\end{enumerate}


\subsection{Macroscopic excitations and thermalization}

Given the density operator $\rho_A$, the first two implications follow~\cite{TasakiTypicalityThermalization, dynamicalqaperiodicity} from the Cauchy--Schwarz inequality:
\begin{equation}
    \Tr_A[\rho_A \proj ] \leq \sqrt{\gamma_A \Tr_A[\proj]},
    \label{eq:macro_CS}
\end{equation}
if we take $\proj$ to be a projector onto different (non)equilibrium subspaces of macroscopic observables in $A$. Here, by ``macroscopic observable'', we really mean a \textit{concentrated} observable: one whose eigenvalues are found within a small distance from their average with overwhelming probability~\cite{KhinchinStatMech, TasakiTypicalityThermalization}. While we will take such concentration to be the defining feature of observables that justify applying the label ``macroscopic'', in many physical examples this behavior is realized when the observable is defined over large (``macroscopic'') regions of a system.

For instance, a particularly relevant class of macroscopic observables over qudits in a set $L \subseteq A$ of size $\ell = |L|$ comprises observables of the form:
\begin{equation}
    Q = \frac{1}{\ell} \sum_{r \in L} z_{r},
    \label{eq:macrocharge_eg}
\end{equation}
where $z_{r}$ is a nondegenerate single qudit observable such as $S_{zr}$ (the computational ``spin'' operator at site $r$). As we will illustrate below, these show the required concentration property when $\ell$ is large. While we will obtain our most concrete expressions for this class of observables in Sec.~\ref{sec:macro_qudit_example}, we will describe the associated reasoning in general terms in Sec.~\ref{sec:generalargs_macro} whose generalization to other concentrated observables is straightforward.

Let $\mathcal{Q}_{\text{all}} \equiv \lbrace Q_{j}\rbrace_{j}$ be the set of $J$ (unique) eigenvalues of $Q$ (usually, highly degenerate) and $\lbrace \lvert Q_{j,v}\rangle\rbrace_{v=1}^{K_j} $ denote the $K_j$ eigenvectors corresponding to each eigenvalue $Q_{j}$ within the reduced Hilbert space $\mathcal{H}_A$. We are specifically interested in projectors $\proj_Q(\mathcal{Q})$  onto the subspace spanned by all eigenvectors corresponding to the eigenvalues in a given set $\mathcal{Q} \subseteq \mathcal{Q}_{\text{all}}$:
\begin{equation}
    \proj_Q(\mathcal{Q}) \equiv \sum_{j: Q_j \in \mathcal{Q}} \left[ \sum_{v=1}^{K_j} \lvert Q_{j,v}\rangle\langle Q_{j,v}\rvert \right].
    \label{eq:Qproj}
\end{equation}

The dimension $D(\mathcal{Q}) \equiv \Tr \proj_Q(\mathcal{Q})$ is often at most exponential in $\ell$, reducing in many cases of interest (such as Eq.~\eqref{eq:macrocharge_eg}) to the so-called ``thermodynamic bound''~\cite{TasakiTypicalityThermalization}:
\begin{equation}
    D(\mathcal{Q}) \leq q^{|A|}\exp\left[-\ell f(\mathcal{Q})\right],
    \label{eq:Qdim}
\end{equation}
where we expect that $f(\mathcal{Q}) \in \Theta(1)$ as $\ell \to\infty$. We will explicitly obtain an expression for $f(\mathcal{Q})$ for the class represented by Eq.~\eqref{eq:macrocharge_eg} in Eq.~\eqref{eq:macrothermobound_f_eg}.

Due to Eq.~\eqref{eq:Qdim}, it follows from Eq.~\eqref{eq:macro_CS} that the probability $p_Q(\mathcal{Q})$ of obtaining an outcome in $\mathcal{Q}$ on measuring the observable $Q$ in the state $\rho_A$ is constrained by:
\begin{equation}
    p_Q(\mathcal{Q})[\rho_A] \equiv \Tr[\rho_A \proj_Q(\mathcal{Q})] \leq \exp\left[\frac{1}{2}\left\lbrace \vphantom{\frac{1}{2}} S_{\max}(A) -  \ell f(\mathcal{Q}) - S_2(\rho_A)\right\rbrace\right].
\end{equation}
It is guaranteed that this probability is at most some $\epsilon_p > 0$ if:
\begin{equation}
    S_2(\rho_A) \geq S_{\max}(A) \left[ 1 - \frac{\ell f(\mathcal{Q})}{S_{\max}(A)} \right] + 2\log\frac{1}{\epsilon_p}.
\end{equation}
For definiteness, let us take $\ell = |A|$, which is essentially without loss of generality as Theorem~\ref{thm:nearmax} can be applied to $A$ chosen such that $A = L$. In this case, if the entropy satisfies
\begin{equation}
    S_2(\rho_A) \geq S_{\max}(A) \left[ 1 - \frac{f(\mathcal{Q})}{\log q} \right] + 2\log\frac{1}{\epsilon_p},
    \label{eq:macro_entropy_constraint}
\end{equation}
it is guaranteed that $\Tr[\rho_A \proj_Q(\mathcal{Q})] \leq \epsilon_p$.


\subsubsection{General arguments}
\label{sec:generalargs_macro}

Now, two choices of interest are of relevance for $\mathcal{Q}$. We will first describe these choices qualitatively but in generality here, and then illustrate our comments for the specific choice of qudit computational state observables in the class \eqref{eq:macrocharge_eg} in Sec.~\ref{sec:macro_qudit_example}; the latter may be easier to follow on a first pass.

In the first place, we would like to probe if the ``number of excitations'' of $Q$ is necessarily extensive. Loosely speaking, this means that the local operators $z_r$ that constitute $Q$ fluctuate considerably over the $\ell$ sites, with an extensive number of values of the $z_r$ being distinct from their extremal values. Let $\lbrace \overline{z}_s\rbrace_{s=1}^{q}$ denote the set of eigenvalues of each $z_r$ with $\overline{z}_1$ being the smallest and $\overline{z}_q$ the largest. Then, the choice $\mathcal{Q} = \mathcal{Q}_1(\delta) \equiv [\overline{z}_1, \overline{z}_1+\delta]$ for sufficiently small $\delta > 0$ gives us a projector $\proj_Q(\mathcal{Q})$ that checks if most of the $z_r$s are near the lowest value $\overline{z}_1$; similarly $\mathcal{Q}  = \mathcal{Q}_q(\delta) \equiv  [\overline{z}_q - \delta, \overline{z}_q]$ gives a check for if eigenvalues are near $\overline{z}_q$. In each case, $\Tr[\rho_A \proj_Q(\mathcal{Q})] \leq \epsilon_p$ would respectively establish that the probability that most of the $z_r$ have values near $\overline{z}_1$ or $\overline{z}_q$ is small. We claim that for such choices of $\mathcal{Q}(\delta)$, $f(\mathcal{Q}(\delta))/(\log q) \in (0,1]$ is finite. Therefore, volume-law entanglement is sufficient to guarantee an extensive number of excitations corresponding to $Q$, i.e.
\begin{equation}
    S_2(\rho_A) \geq c S_{\max}(A),
\end{equation}
where $c = 1-f(\mathcal{Q}(\delta))/\log q$, to leading order in $|A|$ and $n$. We also note that we can combine both counts by choosing $\mathcal{Q} = \mathcal{Q}_2(\delta) \equiv [\overline{z}_1,\overline{z}_{q}]\setminus [\overline{z}_1+\delta, \overline{z}_q-\delta]$.

Secondly, we would like to probe macroscopic thermalization, i.e. if $Q$ itself is close to some equilibrium value $Q_{\eqm}$, by choosing $\mathcal{Q} = \mathcal{Q}_{\neqm}(\delta) \equiv R_Q \setminus [Q_{\eqm}-\delta, Q_{\eqm}+\delta]$ for some sufficiently small $\delta > 0$, where $R_Q$ is the full range of eigenvalues of $Q$. Here, we claim that $f(\mathcal{Q}_{\neqm}(\delta)) \to 0$ as $\delta \to 0$, and in particular $f(\mathcal{Q})/\log q = \epsilon_{\ast}(\delta)$ where $\epsilon_{\ast}(\delta)$ is small for small $\delta$. In this case, \textit{near-maximal} entropy $S_2(\rho_A)$ is sufficient to guarantee that the corresponding nonequilibrium projector $\proj_Q(\mathcal{Q}_{\neqm}(\delta))$ has a low probability in the state $\rho_A$:
\begin{equation}
    S_2(\rho_A) \geq (1-\epsilon_{\ast}(\delta)) S_{\max}(A).
    \label{eq:macroentropyreq}
\end{equation}
Note also that we can write $\mathcal{Q}_2(\delta_2) = \mathcal{Q}_{\neqm}(\delta)$, where $\delta = ((\overline{z}_q-\overline{z}_1)/2)-\delta_2$ with $Q_{\eqm} := (\overline{z}_1+\overline{z}_q)/2$.

\subsubsection{Qudit example}
\label{sec:macro_qudit_example}

Now, consider the specific choice of ``computational'' observables in the local qudit Hilbert space, i.e. with the eigenvalues of $z_r$ each forming the set $\mathbb{Z}_q$ in Eq.~\eqref{eq:macrocharge_eg}. In this case, the $z_r$ can be treated as $\ell$ independent random variables uniformly distributed in $\mathbb{Z}_q$, each with a mean of $(q-1)/2$ and variance of $(q^2-1)/12$; applying Bernstein's bound~\cite{meckes2019book, vershynin2018book} for the mean $Q$ of $\ell$ such variables then gives (see also e.g. Refs.~\cite{TasakiTypicalityThermalization, dynamicalqaperiodicity} for examples of concentration in macroscopic observables in a similar context)
\begin{equation}
    \mathbb{P}\left(\left|Q - \left(\frac{q-1}{2}\right)\right| \geq \delta \right) \leq 2 \exp\left[-\frac{6 \ell \delta^2}{(q-1)(q+1+2\delta)}\right].
    \label{eq:quditmacroconcentration}
\end{equation}
Choosing $\mathcal{Q} = [0,q-1]\setminus(((q-1)/2)-\delta,((q-1)/2)+\delta)$ for the interval of interest in Eq.~\eqref{eq:Qproj}, we obtain from the dimension $D(\mathcal{Q})$ in Eq.~\eqref{eq:Qdim}, on identifying $q^{-|A|}D(\mathcal{Q})$ with the probability on the left hand side of Eq.~\eqref{eq:quditmacroconcentration},
\begin{equation}
    f(\mathcal{Q}) = \frac{6  \delta^2}{(q-1)(q+1+2\delta)}-\frac{\log 2}{\ell}.
    \label{eq:macrothermobound_f_eg}
\end{equation}
Therefore, with $\ell = |A|$, an entropy of
\begin{equation}
    S_2(\rho_A) \geq S_{\max}(A) \left[1-\frac{6  \delta^2}{(q-1)(q+1+2\delta)\log q}\right] + \log \frac{2}{\epsilon_p^2}
    \label{eq:entropymacroconstraint1}
\end{equation}
suffices to ensure that the probability of finding the state in $\proj_Q(\mathcal{Q}_{\neqm}(\delta))$ is at most $\epsilon_p$.

From Theorem~\ref{thm:nearmax}, in the limit of $n\to\infty$ and $\ell \to \infty$, we obtain a direct bound on average-case entropy as a function of depth\footnote{Here, we are accounting for the ceiling function by noting that $\epsilon \leq \exp[-h(G)\lbrace (T/L(G))-1\rbrace/\lbrace C_q L(G)\rbrace]$ at the smallest time $T$ satisfying $[T/L(G)] \geq \lceil C_q [L(G)/h(G)] \log (1/\epsilon)\rceil$.}:
\begin{equation}
    \E_U[S_2(A)] \geq S_{\max}(A) \left[1-\exp\left(-\frac{h(G) [T-L(G)]}{C_q L(G)^2}\right)\right].
    \label{eq:exponentialaveragecasedynamics0}
\end{equation}
By Markov's inequality, with probability at least $(1-\mu)$ for $\mu \in (0,1)$, a random circuit from our ensemble has
\begin{equation}
    S_2(A) \geq S_{\max}(A) \left[1-\frac{1}{\mu}\exp\left(-\frac{h(G) [T-L(G)]}{C_q L(G)^2}\right)\right].
    \label{eq:exponentialaveragecasedynamics}
\end{equation}

It follows that the time required for Eq.~\eqref{eq:entropymacroconstraint1} to hold in at least a $(1-\mu)$ fraction of the circuits we consider is only (neglecting the $\epsilon_p$ term which only contributes to $O(|A|^{-1})$):
\begin{equation}
    T_{\eqm}(\delta) = C_q \frac{L(G)^2}{h(G)} \log\left[\frac{(q-1)(q+1+2\delta)\log q}{6 \mu  \delta^2}\right] + L(G).
    \label{eq:macrothermtime}
\end{equation}
This holds as written for macroscopic thermalization with resolution $\delta$. For extensive excitations with resolution $\delta_2$, we can set $\delta = [(q-1)/2]-\delta_2$, obtaining:
\begin{equation}
    T_{\eqm}(\delta) = C_q \frac{L(G)^2}{h(G)} \log\left[\frac{(q-1)(q-\delta_2)\log q}{3\mu  \left(\frac{q-1}{2}-\delta_2\right)^2}\right] + L(G).
    \label{eq:macroexcitationstime}
\end{equation}
Consequently, extensive excitations to any small resolution $\delta_2$ are generated in finite depth (for finite parameters), and macroscopic thermalization to a resolution $\delta$ is attained in a circuit depth that only diverges logarithmically with $1/\delta$, in almost all circuits in our ensemble. Therefore, macroscopic observables also typically thermalize to finite resolution in finite depth. This will be interesting to contrast with the near-maximal scrambling process shortly, in Sec.~\ref{sec:nearmaxscrambling}.




\subsubsection{Remark on mechanisms of macroscopic thermalization}

In this discussion, we have identified a mechanism of macroscopic thermalization in finite depth based on subsystem entanglement generation (which is formally a subsystem variant of the thermalization mechanism for global mixed initial states discussed in \cite[Theorem C.2]{TasakiTypicalityThermalization}, differing largely only in interpretation). This is in contrast to a general previous focus on mechanisms of macroscopic thermalization over infinitely long times, which do not directly address finite-time or depth mechanisms~\cite{TasakiTypicalityThermalization}. For brevity, let us call this macroscopic thermalization by scrambling. We note that this mechanism simultaneously guarantees the thermalization of every comparably concentrated macroscopic observable in $A$, including for example observables obtained from $Q$ by \textit{any} unitary quantum circuit acting on $A$ before making a measurement. However, it does not imply the macroscopic thermalization of \textit{every} macroscopic observable in the system: a simple example is if after obtaining the state $\rho_A$ by the action of $U$, one acts with $U^\dagger$ before measuring $Q$, which would reverse scrambling and undo macroscopic thermalization. Subsequently, one may follow up on the action of $U^\dagger$ with any unitary $U_{\neqm}$ that generates a state in which $Q$ is nonthermal from the original initial state. At the same time, this mechanism may only occur in quantum systems, and is impossible in classical systems (where no entanglement is generated).

It is interesting to contrast this finite-depth mechanism of macroscopic thermalization by scrambling with a different finite-time mechanism of macroscopic thermalization by partial ergodicity proposed in \cite{dynamicalqaperiodicity}. In the latter, \textit{all} sufficiently concentrated macroscopic observables across the system, including those obtained from a given observable $Q$ by the action of an arbitrary global circuit $U_{\text{arb}}$ before measurement, are each guaranteed to thermalize at \textit{almost all} times. However, no specific statement can be made about a specific instant of time. Further, the partial ergodicity mechanism broadly applies across classical and quantum systems, and only requires computing the return probability of a family of initial states.


This suggests that the scrambling mechanism illustrated here may be useful in obtaining strong instantaneous finite-time constraints on macroscopic thermalization in such random circuit systems that are analytically solvable (at least, for now, with high probability over an ensemble of circuits), while the partial ergodicity mechanism may provide finite time constraints in less solvable systems without being distinctively sensitive to entanglement-based macroscopic thermalization.


\subsection{Near-maximal scrambling}
\label{sec:nearmaxscrambling}

The generation of entanglement between two subsystems can be intuitively understood as an approximate isometric encoding of the smaller subsystem into a subspace of the other subsystem of the same dimension. This allows a class of ``Hayden-Preskill'' type recovery protocols~\cite{HaydenPreskill, YoshidaKitaev, YoshidaYao, scramblingSWAP} in which a high degree of entanglement generation between these subsystems (here effectively termed ``scrambling'') allows reconstructing the original state of the smaller subsystem with access to only (a part of) the larger subsystem.

Such a recovery procedure can often be cast as a quantum teleportation protocol~\cite{YoshidaKitaev, scramblingSWAP}, of which the simplest variant is probably (one direction of the bidirectional protocol in) Ref.~\cite{scramblingSWAP}. For the latter, purity being near-minimal is a necessary condition for teleportation with isometric encoding error $0 \leq \delta_{\upsilon} \ll 1$ (which means that every operator inner product in $A$ is encoded in its complement with a \textit{relative} error of only $\delta_{\upsilon}$~\cite{scramblingSWAP}):
\begin{equation}
    \gamma_A \leq \frac{1}{q^{|A|} (1-\delta_{\upsilon})}.
\end{equation}
This corresponds to
\begin{equation}
    S_2(\rho_A) \geq S_{\max}(A) - \log \frac{1}{1-\delta_{\upsilon}}
\end{equation}
being a necessary condition for teleportation. A full sufficient condition for teleportation requires constraining the individual eigenvalues of the reduced density operator $\rho_A$, which we cannot obtain from $S_2$ alone.

Once again, using Theorem~\ref{thm:nearmax} here with Markov's inequality as in Eq.~\eqref{eq:exponentialaveragecasedynamics}, with the identification $\varepsilon = -\log(1-\delta_{\upsilon})/S_{\max}(A)$, this near-saturation of $S_2 \geq S_{\max}(A)(1-\epsilon)$ is guaranteed to occur in a fraction $(1-\mu)$ of circuits by the timescale:
\begin{equation}
    T_{\scrtime}(\delta_{\upsilon}) = C_q \frac{L(G)^2}{h(G)} \log \left[\frac{S_{\max}(A)}{\mu\log\frac{1}{1-\delta_{\upsilon}}}\right]+ L(G).
    \label{eq:scrtime}
\end{equation}
In particular, for $(n/2) \gg |A| = \Theta(n)$ in the large $n$-limit, the $\log S_{\max}(A)$ term dominates (if the other parameters remain finite) and this recovers the $T_{\scrtime} \sim \log n$ behavior expected in ``fast scrambling'' $k$-local circuits~\cite{HaydenPreskill, SekinoSusskind, LashkariFastScrambling}, where connectivity arguments (see also \cite{BentsenGuLucasScrambling, LucasReview}) suggest that information cannot scramble across all subsystems until a depth $T = \Omega(\log n)$ when $|A| = \Theta(n)$ (on which we will have more to say in Sec.~\ref{sec:mechanisms}).

In summary, we have established timescales constraining the onset of various operational behaviors for an overwhelming fraction of circuits in our ensemble across Eqs.~\eqref{eq:macroexcitationstime}, \eqref{eq:macrothermtime}, and \eqref{eq:scrtime}, which together take the general form
\begin{equation}
    T(\delta_c) = \beta \log M(\delta_c) + L(G),
\end{equation}
where $\delta_c$ is a constant-dependent resolution parameter, $\delta_c \in \lbrace \delta_2, \delta, \delta_{\upsilon}\rbrace$, and $M(\delta_c)$ is $O(1)$ for extensive excitations, divergent as $1/\delta^2$ for macroscopic thermalization with $\delta \to 0$ (we expect that $\delta$ remains nominally finite as $n\to\infty$), and scales as $|A|$ for near-maximal scrambling. The $L(G)$ just accounts for a minimum of one complete cycle of connectivity before these bounds apply nontrivially.
Additionally,
\begin{equation}
    \beta = \left[\frac{2 \log q}{\log \left(\frac{q^2+1}{2q}\right)}\right] \frac{L(G)^2}{h(G)}
    \label{eq:circuitefftemp}
\end{equation}
is an effective timescale that is set only by the connectivity properties of the graph and a prefactor (in brackets) that depends on the local Hilbert space dimension $q$. We have suggestively denoted it $\beta$, commonly used for (various distinct notions of) the inverse temperature for scrambling in Hamiltonian systems~\cite{SekinoSusskind, vikram2026proof}, partly in connection with the question of whether $\beta$ indeed behaves like an emergent effective temperature for random circuit dynamics on graphs, set only by its connectivity properties. We cannot further substantiate this speculation here as our results only provide bounds on circuit dynamics rather than establishing if the actual dynamics itself follows this emergent timescale, or if other \textit{nonequilibrium} statistical properties agree with the corresponding temperature scale\footnote{By the very fact of near-maximal entanglement generation, the equilibrium thermal state for almost all circuits here is best described as an infinite temperature state, but it is possible that $\beta^{-1}$ may instead appear as a characteristic energy scale in various nonequilibrium or time-dependent probes.}.


\section{Discussion: Mechanisms and timescales of entanglement generation}
\label{sec:mechanisms}

Now we will return to some of the motivating questions behind this work\footnote{Focusing mainly on the case of stronger-than-mere-volume-law entanglement for qudits, especially near-minimal purity.}, examine to what extent our work addresses them, and point out what appear (to us) to be unresolved conceptual questions in the literature.

The question of the time or circuit depth required to generate a certain degree of entanglement has been of considerable interest, especially with directed focus on the problem stemming from the study of scrambling~\cite{HaydenPreskill, SekinoSusskind} in the context of the black hole information paradox. For a $k$-local system of $n$ qudits, a depth of $\log n$ being necessary or sufficient
to generate some degree of ``scrambling'' has remained a prominent quantitative guiding principle, with several works approaching this depth in different ways, e.g.~\cite{LashkariFastScrambling, BentsenGuLucasScrambling, LucasEntanglementVsOTOC, LucasReview, schuster2025strong}, a family to which our results --- especially Theorem~\ref{thm:nearmax} --- also belong. Rather than focus on the specific $\log n$ statement, however, we will focus here on the mechanisms responsible for each statement to examine how well they connect.

Intuitively, the $\log n$ behavior is often motivated~\cite{SekinoSusskind, LucasReview} as follows. On a $k$-local graph with $n$ nodes each consisting of a qudit, information on any given qudit can spread to only $k^t$ qudits in depth $t$, therefore requiring a time $t\geq \log_k n$ to cover all $n$ qudits. Strictly speaking, this argument proceeds through the \textit{mutual information}~\cite{HosurQiRobertsYoshida, YoshidaKitaev} between \textit{any} pair of qudits (and sets of larger subsystems), associated with recovery of a given qudit from any $O(1)$ subset of other qudits in the Hayden-Preskill protocol~\cite{HaydenPreskill, YoshidaKitaev} (given an initial EPR resource involving the full system). Our results above, and (parts of) many past works~\cite{LashkariFastScrambling, BentsenGuLucasScrambling, schuster2025strong} focus instead on the entanglement entropy of a subsystem, without any concern for which part of the complement this entanglement is with\footnote{\cite{schuster2025strong} mainly focuses on the formation of a design by Haar random circuits, for which it only finds a $\poly(\log n)$ depth to be sufficient without ancillas, but this ensemble mechanism does not appear to be directly relevant to our discussion of individual systems. Our statement above instead refers specifically to their results on R\'{e}nyi entropy.}. While $\log n$ depths are indeed obtained for entanglement in these cases, it is not clear to us to what extent this is related to the mutual information mechanism.

Applying the aforementioned type of mutual information reasoning to the entropy of a subsystem gives very different results. For any given subsystem $A$ with $|A| \leq n/2$, the depth required to generate even maximal entanglement is exactly $1$: for each qudit in $A$, we identify a counterpart in the complementary subsystem $\overline{A}$, and apply a $2$-qudit gate that prepares a maximally entangled $2$-qudit state to each such pair in parallel. Here, however, each pair still remains in a pure $2$-qudit state, and therefore (near-)maximal entanglement across all subsystem cuts is not yet achieved. It is for building towards the latter --- near-maximal entanglement across almost all cuts (as $n\to\infty$) --- that our results above, such as Theorems~\ref{thm:rqc3} and \ref{thm:nearmax}, provide nontrivial bounds.

Theorem~\ref{thm:rqc-typicality} shows that in all but an exponentially small fraction of random circuits, all but an exponentially small fraction of subsystems attain volume law entanglement for any finite resolution $\epsilon$. Therefore, the specific dynamics of entanglement generation (restricting to a typical subsystem $A$ with $|A| \ll n$ that attains such entanglement, for simpler expressions) with depth $t$, when ($t$ is large enough so that) $S_2 \geq S_{\max}(1-\epsilon)$ for some small $\epsilon$, can be written schematically as (see Eq.~\eqref{eq:exponentialaveragecasedynamics})
\begin{equation}
    S_{2} \gtrsim S_{\max}\left(1 - \frac{1}{\mu}e^{-t/\beta}\right),
    \label{eq:schematic_S2_exp_saturation}
\end{equation}
where $\beta$ is given by Eq.~\eqref{eq:circuitefftemp}.
This is similar to the dynamics conjectured previously for $k$-local Hamiltonian systems~\cite{BentsenGuLucasScrambling}, except that here we emphasize the necessity of establishing near-maximal entanglement across a range of subsystems rather than just one (as suggested by the depth-$1$ maximal entanglement argument above).

Separately without restricting to regimes of high entanglement, Theorem~\ref{thm:nearmax} also gives for each subsystem an average-case bound over random circuits that is uniform over all (large) depths/times $t$, stated more formally in Eq.~\eqref{eq:exponentialaveragecasedynamics0}:
\begin{equation}
        \E_U\left[ S_{2}\right] \gtrsim S_{\max}(1 - e^{-t/\beta}).
    \label{eq:schematic_S2_exp_saturation_avg}
\end{equation}
Such an exponential saturation profile of ensemble-averaged entanglement has also been observed in non-deterministic architectures \cite{ODPGenericEntanglement}, but with $\beta = \Theta(n^{2})$ (with each layer containing one random gate between a random pair of qubits) unlike (usually) finite $\beta$ in our case.

As discussed in Sec.~\ref{sec:op}, this profile gives near-maximal entanglement entropy with fixed relative error in constant depth $t=O(1)$, and with fixed absolute error (i.e. near-minimal purity with fixed relative error) in logarithmic depth (say) $t = C \log_k |A|$.
But as per the mutual information reasoning described above, even the latter case (minimal purity) corresponds to information from a single qudit spreading only to $\sim |A|^C$ other qudits, and therefore information from the subsystem $A$ spreading to at most a subsystem of size $\sim |A|^{C+1}$. While such entanglement (if accompanied by near-maximal entanglement in all higher measures to high resolution) is sufficient for information recovery from the full complementary subsystem~\cite{scramblingSWAP}, stronger bounds involving mutual information spread across a large fraction of the complementary subsystem are necessary for recovery from arbitrary (sufficiently large) subsets of qudits as in the original Hayden-Preskill setting~\cite{HaydenPreskill, YoshidaKitaev}. Here, of course, one might expect bounds that scale as precisely $\log n$ rather than $\log |A|$, with the latter reducing to the former only for $|A| = \Theta(n)$.




It is also interesting to contrast the exponential approach to entropy saturation in Eq.~\eqref{eq:schematic_S2_exp_saturation} with the fastest allowed rate of entropy generation for a given subsystem $A$ in continuous time dynamics without locality restrictions~\cite{vikram2026proof}. Such bounds apply to a certain exponential average $\widetilde{S}_2(t) \equiv -\log\left(q^{-|A|}\sum_{k=1}^{q^{|A|}}\exp(-S_2(\rho_{A,k}(t)))\right)$ at each time $t$, where $k$ varies over an orthonormal basis of pure initial states $\rho_{A,k}(0)$ in $A$. Here, outside an exceptional set of times of finite length, one obtains an exponential bound on entropy growth for each system:
\begin{equation}
    \widetilde{S}_2(t) \leq \Lambda \exp(\mathcal{E} t).
\end{equation}
where $\mathcal{E}$ and $\Lambda$ are set by an effective temperature and other energetic properties of the initial state of the complementary subsystem (and can, in general, depend on $n$ especially given that the unit of $t$ is arbitrary in continuous time). Here, the time required for $\widetilde{S}_2 \approx S_{\max}$ again scales as $t\sim \log S_{\max} \sim \log |A|$ in its entropy-dependent part, but seemingly for entirely different reasons (an analyticity-based formulation of a many-body energy-time uncertainty principle~\cite{dynamicalqspeedlimit} with energy parameter $\mathcal{E}$~\cite{vikram2026proof}) from the previous case.

It appears then that some logarithmic dependence on (subsystem or system) size of the depth required to generate entanglement emerges in different cases, from different exponentials in the dynamics of entanglement generation, but from very different fundamental mechanisms that lead to different forms of entanglement dynamics. In particular, we are not aware of a bound that captures the mutual information reasoning above~\cite{SekinoSusskind} leading to a rigorous $\log n$ bound in individual systems in a quantitatively exact manner. As existing results do not appear to proceed by this mechanism, it will be interesting to explore how to rigorously formulate such a bound in future work.

\vspace{2mm}
\noindent
\textbf{Acknowledgments.}
L.S. acknowledges support from the U.S.~Department of Energy, Office of Science, Accelerated Research in Quantum Computing, Fundamental Algorithmic Research toward Quantum Utility (FAR-Qu), and from the NRC Research Associateship Program at the National Institute of Standards and Technology (NIST).
A.V. was supported by NIST, by the National Science Foundation under Grant Number PHY-2317149 (Physics Frontier Center), and by the Heising-Simons Foundation under Grant 2024-4848.

GPT-5.6 Sol was used for coming up with proof ideas and methods in Sections~\ref{sec:rqc} and \ref{sec:lon}. 
The human authors formulated the research problems based on questions emerging from their recent work, developed the interpretation of results in terms of the connection between different levels of entanglement and operational criteria, and wrote the paper.
The authors asked GPT-5.6 Sol about the depth required for average-case volume-law entanglement generation across all subsystem cuts, about a possible isoperimetric coefficient/spectral gap conjecture, and about extensions to near-maximal entanglement and typicality. To the authors' surprise the answer to the first question was 3.
GPT-6 Pro (Astra) and GPT-6 (Sol) were used to identify previous results in the literature that are related to some of these results, as well as for general checking and proofreading.

\bibliographystyle{amsalpha_edit}
\bibliography{depth3.bib}

\end{document}